\documentclass[a4paper,fleqn]{article}
\usepackage[numbers,sort&compress]{natbib}
\usepackage{graphicx}
\usepackage{latexsym}
\usepackage{amsmath,amssymb}
\usepackage{dcolumn}
\usepackage{float}
\usepackage{caption}

\RequirePackage{microtype}
\RequirePackage{mathptmx}
\RequirePackage{amsmath,amssymb,bm}
\RequirePackage{graphicx,booktabs,xurl}
\RequirePackage[numbers,sort&compress]{natbib}
\RequirePackage[colorlinks,citecolor=blue,urlcolor=blue,linkcolor=blue]{hyperref}
\RequirePackage{orcidlink}

\newcommand{\Hunit}{\ensuremath{\mathrm{km\,s^{-1}\,Mpc^{-1}}}}
\newcommand{\dd}{\mathrm{d}}
\newcommand{\tr}{^{\mathsf T}}
\newcommand{\vtheta}{\bm{\theta}}
\newcommand{\vy}{\bm{y}}
\newcommand{\vL}{\bm{L}}
\newcommand{\vc}{\bm{C}}

\begin{document}
\captionsetup[figure]{labelfont={bf},labelformat={default},labelsep=space,name={Fig.}}

\title{{\bf A systematic test of redshift-dependent luminosity evolution in Type Ia supernovae}
\author{\normalsize Jian Hu$^{1}$\thanks{Corresponding Author(J. Hu): Email: dg1626002@smail.nju.edu.cn}, \  
Chen Wang$^{2}$, \ 
Yi Liu$^{3}$, \ 
and Jianping Hu$^{4,5}$\thanks{Corresponding Author(J. P. Hu): Email: hjp1206@163.com; hjp2022@nju.edu.cn} \\
   \normalsize \emph{$^{1}${Institute of Astronomy and Information, Dali University, Dali 671003, People's Republic of China}}\\ \normalsize
   \normalsize \emph{$^{2}${School of General Education and Foreign Languages, Anhui Institute of Information Technology, }} \\ \normalsize \emph {Wuhu 241100, People's Republic of China}\\
   \normalsize \emph{$^{3}${Department of Engineering, Dali University, Dali 671003, People's Republic of China}} \\
   \normalsize \emph{$^{4}${Ministry of Education Key Laboratory for Nonequilibrium Synthesis and Modulation of Condensed Matter, }}\\ \normalsize \emph{School of Physics, , Xi'an Jiaotong University, Xianning West Road, Xi'an 710049, People's Republic of China} \\ \normalsize
   \normalsize \emph{$^{5}${Key Laboratory of Modern Astronomy and Astrophysics (Nanjing University), Ministry of Education,}}\\ \normalsize \emph{Xianlin Road, Nanjing 210023, People's Republic of China}}}
   
\date{}
\maketitle \baselineskip 0.3in

{\bf Abstract} \ { The possible redshift evolution of the standardized Type Ia supernova absolute magnitude $M_B$ has important implications for the Hubble tension. However, its statistical significance and robustness remain uncertain. We investigate this possibility using the public SH0ES and Pantheon+ likelihood products, with full covariance propagation. For the coupled SH0ES R22 distance ladder ($0.0233<z_{\rm HD}<0.15$), a linear drift yields $\epsilon=-0.14\pm0.24\;\mathrm{mag}\,z^{-1}$ and $H_0=72.80\pm1.08\;\Hunit$. These results remain consistent with constant $M_B$ across different redshift cuts and survey subsets. For the Pantheon+ sample ($z_{\rm HD}>0.01$), we test three transition templates: a saturating ramp, an abrupt step, and a delayed ramp. Their low-$H_0$ global optima are strongly influenced by 62 light curves in $0.01<z_{\rm HD}<0.015$. None of the templates reaches statistical significance after look-elsewhere calibration or familywise multiplicity control. Their signals also weaken when the peculiar-velocity dispersion is increased. Injection tests further show limited detection power ($42\%$--$50\%$) at the observed low-redshift transition scales. Within the adopted public data products, we find no significant evidence for $M_B$ evolution. These results highlight the sensitivity of transition signals to nearby supernovae and peculiar-velocity uncertainties. Caution is therefore warranted when invoking supernova luminosity evolution to explain the Hubble tension.
}


\section{Introduction}
\label{sec:intro}
The Hubble tension is one of the central open problems in modern cosmology \cite{Valentino, huwang,hu2026}. Local distance ladder determinations anchored by Cepheids and Type Ia supernovae (SNe Ia) yield $H_0=73.04\pm1.04\;\Hunit$ in the SH0ES and Pantheon+ analysis \cite{riess}, following earlier HST and Gaia era calibrations \cite{riess2016,riess2018,riess2019}. In contrast, early universe inferences from Planck cosmic microwave background observations under flat $\Lambda$CDM give $H_0=67.4\pm0.5\;\Hunit$ \cite{planck}. Reviews show that resolving this discrepancy requires distinguishing modifications of the cosmic expansion history, such as early dark energy \cite{poulin2019,kamionkowski2023}, from shifts in the local calibration or the standardized SN Ia absolute magnitude $M_B$ \cite{bernal2016,verde2019,knox2020,di2021,schoneberg2022,shah2021,abdalla2022,camarenamarra2021,efstathiou2021,camarenamarra2023}.

Because $M_B$ sets the absolute zero point linking SN Ia luminosity distances to $H_0$, any redshift dependence in $M_B$ can bias local inferences of the expansion rate. Since the discovery of cosmic acceleration \cite{riess1998,perlmutter1999,20251063H}, SN Ia distances have relied on empirical standardization of peak magnitude, stretch, and color \cite{tripp1998,guy2007}, refined across the JLA, Pantheon, and Pantheon+ compilations \cite{betoule2014,scolnic2018,scolnic,brout,202436H,2024215H}. Local anchors and independent rungs include megamasers, detached eclipsing binaries, Cepheids, TRGB, Miras, and recent JWST observations \cite{reid2013,pesce2020,pietrzynski2019,janglee2017,freedman2019,freedman2021,huang2020,riess2023,riess2024jwst,freedman2024}. On the supernova side, Hubble residuals correlate with host galaxy mass and star formation \cite{kelly2010,rigault2013,rigault2018}, motivating debates over progenitor age evolution \cite{kang2020,rose2020}, cosmic opacity \cite{hu2017}, and bias corrections \cite{kessler2017,brout2020}. Local cosmic variance, peculiar velocities, and cross survey calibration also affect low and high redshift Hubble residuals \cite{marra2013,wu2017,kenworthy2019,carr2022,peterson,des2024,union3,desi2024,calderon2024,desdovekie2026}.

Recent tests of $M_B(z)$ on SH0ES and Pantheon+ fall into two main categories. Studies searching for smooth monotonic drift, including Pantheon+ tomography \cite{wang2023epjc}, Gaussian process reconstructions \cite{2022576H,dinda2023}, and distance duality tests with strong lenses, clusters, and DESI BAO \cite{hu2023prd,hu2026aa_cddr}, generally find no significant evolution. In contrast, studies motivated by a rapid transition in the effective gravitational constant $G_{\rm eff}$ near $z_t\simeq0.01$ \cite{marra2021}, as well as phenomenological step, ramp, and binned Pantheon+ analyses \cite{perivolaropoulos2022,perivolaropoulos2023,transition,malekjani2023,mukherjee2024}, have reported low redshift offsets in $M_B$ that shift the best fit $H_0$ downward toward Planck.

Previous transition studies used different templates, calibration treatments, and redshift cuts. Five concrete questions therefore remain open within a single full covariance likelihood:
(i) how tightly the coupled SH0ES R22 distance ladder constrains a linear drift across $0.0233<z_{\rm HD}<0.15$;
(ii) which nearby Pantheon+ records drive low $H_0$ transition optima and how the full likelihood profile responds to continuous changes in the lower cutoff $z_{\min}$;
(iii) whether this sensitivity persists across distinct transition templates (a continuous saturating ramp, an abrupt step, and a delayed ramp from $z_0=0.01$) and when calibrator anchors are held fixed;
(iv) what statistical power the released Pantheon+ sample has to detect a $-0.15\;\mathrm{mag}$ transition at representative values of $z_t$; and
(v) how sensitive the nearby shell preference is to sample composition, sky dipole structure, and peculiar velocity weighting.

To systematically address these questions, we investigate a range of factors that may affect the inference of redshift-dependent luminosity evolution in Type Ia supernovae. The primary analysis combines a full-covariance linear $M_B(z)$ fit to the 3492 equation SH0ES R22 system with a three-template transition analysis of the 1657 Pantheon+ light curves at $z_{\rm HD}>0.01$, including look-elsewhere calibration, familywise error control, and injection–recovery tests. The robustness analysis further investigates the origin and stability of the nearby-transition preference. It includes cutoff scans, subsample and leave-one-out tests, $\Delta\chi^2$ decomposition, null simulations, catalog covariates, peculiar-velocity dispersion variations, and external $\Omega_m$ priors. Boundary tests using all 1701 light curves and $z_{\rm CMB}$ are presented in Appendix \ref{app:secondary}. This paper is organized as follows: Section \ref{sec:methods} describes the data, likelihoods, and methodology. Section \ref{sec:results} presents the constraints on linear and transition-like luminosity evolution, together with the statistical significance and robustness tests. Section \ref{sec:discussion} discusses the physical implications of our results and compares them with previous studies. Finally, we summarize our main conclusions in section \ref{sec:conclusion}.

\section{Data, likelihood, and methodology}
\label{sec:methods}

\subsection{SH0ES R22 distance ladder matrices and linear drift}

Riess et al.\ \cite{riess,release} compressed Cepheid photometry, crowding corrections, Wesenheit magnitudes, geometric anchors, and Pantheon+ SN Ia standardization into a coupled linear Gaussian system $(\vy,\vL,\vc)$ with $n=3492$ equations and $k=47$ parameters:
\begin{equation}
 \vy=\vL\vtheta+\bm{\varepsilon},\qquad
 \langle\bm{\varepsilon}\rangle=0,\qquad
 {\rm Cov}(\bm{\varepsilon})=\vc.
\label{eq:matrix}
\end{equation}
Here $n=3492$ is the dimension of the linear system rather than a count of independent observations. The equations divide into four blocks:
\begin{enumerate}
\item \emph{Cepheid measurements (3130 rows).} Across NGC~4258, the LMC, M31 (55 Cepheids constraining the period luminosity slope with free $\mu_{\rm M31}$), and 37 SN host galaxies,
\begin{equation}
 \begin{aligned}
 m^W_{H,i,j}={}&\mu_i+M^W_{H,1}+b_W(\log_{10}P_{i,j}-1)+Z_W[\mathrm{O/H}]_{i,j}+\delta_{i,j}\Delta zp.
 \end{aligned}
\label{eq:plz}
\end{equation}
Column 42 of the published design matrix stores the shifted slope $\tilde b_W=b_W+3.285$, so we restore $b_W=\widehat\theta_{42}-3.285$.
\item \emph{Calibrating SNe Ia (77 rows).} The 77 light curves of 42 physical SNe Ia (43 distinct catalog \texttt{CID} strings, since SN~2005df appears as both \texttt{2005df} and \texttt{2005df\_ANU}) follow $m_{B,k}^{\rm corr}=\mu_{i(k)}+M_B$.
\item \emph{External constraints (8 rows).} Direct Gaussian priors encode HST and Gaia EDR3 Milky Way Cepheid parallaxes on $M^W_{H,1}$, geometric anchor uncertainties on $\Delta\mu_{\rm N4258}$ and $\Delta\mu_{\rm LMC}$, priors on $Z_W$, $\Delta zp$, and $\tilde b_W$, and one constrained unused slot (column 45) pinned to zero for full column rank. Because this slot is identical in baseline and extended models, it cancels in $\Delta\chi^2$, $\Delta\mathrm{AIC}$, and $\Delta\mathrm{BIC}$.
\item \emph{Hubble flow SNe Ia (277 rows).} Over $0.0233<z_{\rm HD}<0.15$, $\vy$ stores magnitudes reduced with the third order cosmographic expansion at fixed $(q_0,j_0)=(-0.55,1)$,
\begin{equation}
 \begin{aligned}
 &m_{B,k}^{\rm corr}-25-
 5\log_{10}\!\left[\frac{\mathcal D(z_k)}{\mathrm{km\,s^{-1}}}\right]
 =M_B-g,\\
 &\mathcal D(z)=cz\bigg[1+\frac{1-q_0}{2}z-\frac{1-q_0-3q_0^2+j_0}{6}z^2\bigg],
 \end{aligned}
\label{eq:hf_sn}
\end{equation}
where $g\equiv 5\log_{10}[H_0/(\Hunit)]$.
\end{enumerate}

We solve the generalized least squares (GLS) system without diagonal approximation via Cholesky whitening $\vc=\bm{B}\bm{B}\tr$, $\widetilde{\vy}=\bm{B}^{-1}\vy$, $\widetilde{\vL}=\bm{B}^{-1}\vL$, and thin QR decomposition $\widetilde{\vL}=\bm{Q}\bm{R}$:
\begin{equation}
 \begin{aligned}
 \widehat{\vtheta}=\bm{R}^{-1}\bm{Q}\tr\widetilde{\vy},\ 
 {\rm Cov}(\widehat{\vtheta})=\bm{R}^{-1}\bm{R}^{-\mathsf T}, \ 
 \chi^2_{\min}=\|\widetilde{\vy}-\widetilde{\vL}\widehat{\vtheta}\|_2^2 .
 \end{aligned}
\label{eq:gls}
\end{equation}
The baseline system has $\mathrm{dof}=3492-47=3445$ and $\chi^2_{\min}=3552.76$ ($\chi^2/\mathrm{dof}=1.031$).

Our primary R22 extension appends one column for a linear drift,
\begin{equation}
 M_B(z)=M_{B,0}+\epsilon z ,
\label{eq:linear}
\end{equation}
evaluated at $z_{\rm HD}$ on the $77+277=354$ SN rows and zero elsewhere. Since the flat $\Lambda$CDM lookback time satisfies $t_L(z)=z/H_0+\mathcal{O}(z^2)$ for $z\le0.15$, Eq.~(\ref{eq:linear}) is equivalent to a first order drift in lookback time over the R22 range. Because the R22 Hubble flow begins at $z_{\rm HD}=0.0233$, it tests linear evolution across $0.0233<z_{\rm HD}<0.15$ and does not probe localized transitions below $z_{\rm HD}\simeq0.02$. In exploratory checks we replace only the evolution column with $z_{\rm CMB}$ or $z_{\rm HEL}$ at fixed $(\vy,\vL,\vc)$, or drop rows for redshift cuts and individual Pantheon+ \texttt{IDSURVEY} groups using the matching principal submatrix of $\vc$.

\subsection{Pantheon+ likelihood and three transition templates}
\label{sec:pantheon_scan}

To test localized or saturating transitions across Pantheon+ out to $z_{\rm HD}=2.261$, we adopt flat $\Lambda$CDM distances following the Pantheon+ convention \cite{scolnic,brout,carr2022}:
\begin{equation}
 \begin{aligned}
 E(z;\Omega_m)&=\left[\Omega_m(1+z)^3+1-\Omega_m\right]^{1/2},\\
 D_L&=\frac{c(1+z_{\rm HEL})}{H_0}
   \int_0^{z_{\rm HD}}\frac{\dd z'}{E(z';\Omega_m)} .
 \end{aligned}
\label{eq:pantheon_distance}
\end{equation}
Here $(1+z_{\rm HEL})$ accounts for heliocentric time dilation and photon energy shift, while the comoving integral runs to the peculiar velocity corrected redshift $z_{\rm HD}$. Defining $\widehat D_L\equiv H_0 D_L$ (in $\mathrm{km\,s^{-1}}$), Hubble flow entries are $m_B^{\rm corr}-25-5\log_{10}[\widehat D_L/(\mathrm{km\,s^{-1}})]$ and the 77 calibrator entries are $m_B^{\rm corr}-\texttt{CEPH\_DIST}$.

We evaluate three parametric templates under this shared likelihood, 77 light curve calibrator rung, and full published \texttt{STAT+SYS} covariance:
\begin{equation}
 M_B(z)=M_{B,0}+A\,f_m(z;z_t),
\label{eq:general_template}
\end{equation}
where $A\equiv\Delta M_B$ is the plateau offset (mag) and $f_m(z;z_t)\in[0,1]$ takes one of three forms:
\begin{enumerate}
\item \emph{Continuous saturating ramp ($z_0=0$):} $f_{\rm sat}(z;z_t)=\min(z/z_t,1)$, with slope $\epsilon=A/z_t$ for $z<z_t$;
\item \emph{Abrupt step transition:} $f_{\rm step}(z;z_t)=\Theta(z-z_t)$ ($0$ for $z<z_t$ and $1$ for $z\ge z_t$) \cite{perivolaropoulos2022,perivolaropoulos2023};
\item \emph{Delayed saturating ramp ($z_0=0.01$):} $f_{\rm Liu}(z;z_t)=\mathrm{clip}[(z-z_0)/(z_t-z_0),0,1]$ for $z_t>z_0=0.01$ \cite{transition}.
\end{enumerate}

We work with parametric templates rather than independent redshift binned estimates of $M_B$. Because added evolution parameters can couple with $H_0$, $M_{B,0}$, and $\Omega_m$, a nonzero fitted value of $A$ or $\epsilon$ does not automatically indicate physical luminosity evolution. Since $A=\Delta M_B$ stays finite as $z_t\to 0$ whereas $\epsilon=A/z_t$ diverges, we report $A$ alongside $H_0$ and treat low $z_t$ optima as effective local magnitude offsets.

For fixed $(\Omega_m,z_t)$, Eq.~(\ref{eq:general_template}) is linear in $\bm{\beta}=(M_{B,0},g,A)\tr$ and solved with the same Cholesky whitened QR solver:
\begin{equation}
 \chi^2(\bm{\beta}\mid\Omega_m,z_t)=(\bm{y}-\bm{X}\bm{\beta})\tr\vc^{-1}(\bm{y}-\bm{X}\bm{\beta}).
\label{eq:pantheon_gls}
\end{equation}
We profile over $\Omega_m\in[0.05,0.65]$ in steps of $0.0025$ (241 nodes; 121 nodes with $\Delta\Omega_m=0.005$ in the large Monte Carlo ensembles, matching the 241 node optima within $\le0.02\;\Hunit$) and $z_t\in[10^{-4},z_{\max}]$ on a log linear mesh augmented by all observed redshifts. For $f_{\rm step}$, unique observed redshifts form an exact sufficient grid; for $f_{\rm Liu}$, $z_t>0.01$. A $3\times$ finer $z_t$ mesh with $\Delta\Omega_m=0.001$ shifts best fit $H_0$ by $\le0.014\;\Hunit$ and $\chi^2_{\min}$ by $\le0.003$. Because published \texttt{m\_b\_corr}, \texttt{CEPH\_DIST}, and \texttt{STAT+SYS} covariance are held fixed without retraining light curve standardization or BBC bias simulations, all Pantheon+ fits are conditional residual tests. On $0.0233\le z_{\rm HD}<0.8$, the empty gap between the highest calibrator ($z_{\rm HD}=0.01682$) and lowest Hubble flow SN ($z_{\rm HD}=0.02343$) makes $A$ and $g$ degenerate at fixed $\epsilon$ inside the gap under $f_{\rm sat}$; observed global minima lie outside this gap ($z_t=0.0316$).

\subsection{Look elsewhere calibration, injection power, and attribution diagnostics}

Because $z_t$ is unidentified when $A=0$, asymptotic $\chi^2$ thresholds do not apply. For each dataset and template, we calibrate $T_{\rm obs}=\chi^2_{\rm null}-\min_{\Omega_m,z_t}\chi^2_{\rm ev}$ against $N_{\rm sim}=3000$ correlated Gaussian mocks drawn from the constant $M_B$ best fit and covariance $\vc$, refitting every mock on the same $(\Omega_m,z_t)$ grid:
\begin{equation}
 \begin{aligned}
 p_{\rm scan}&=\frac{1+N(T_{\rm sim}\ge T_{\rm obs})}{1+N_{\rm sim}},\\
 \sigma_{\rm MC}&=\sqrt{\frac{p_{\rm scan}(1-p_{\rm scan})}{1+N_{\rm sim}}}.
 \end{aligned}
\label{eq:bootstrap_p}
\end{equation}
Baseline saturating scans use seed \texttt{20261122}, while step, delayed, and prior constrained runs use deterministic seeds derived from \texttt{20261130}.

To evaluate false positive control across the three templates and benchmark sensitivity to real signals on the released $z_{\rm HD}>0.01$ sample (1657 light curves), we perform an injection and recovery simulation. First, $N_{\rm null}=2000$ shared correlated constant $M_B$ mocks give empirical $95\%$ ($\alpha=0.05$) and $99\%$ ($\alpha=0.01$) look elsewhere critical thresholds $T_{\rm crit}$ for each template, along with the three template familywise minimum $p$ probability $p_{\rm FWER}$. Second, for each template and low redshift benchmarks $z_t\in\{z_{t,\rm obs},0.02,0.05\}$, we inject synthetic signals $A_{\rm inj}\,f_m(z;z_t)$ with $A_{\rm inj}\in\{0,-0.05,-0.10,\allowbreak -0.15,-0.20,-0.25,-0.30\}\;\mathrm{mag}$ into $N_{\rm inj}=1000$ correlated noise realizations (using common random numbers across $A_{\rm inj}$ at fixed $(m,z_t)$) and measure $P(T_{\rm sim}\ge T_{\rm crit,95\%})$. We also run $N_{\rm inj}=1000$ high redshift benchmarks at $z_t=0.50$ and $z_t=1.00$ for $A_{\rm inj}=-0.15\;\mathrm{mag}$. The vectorized evaluator agrees algebraically with direct QR profiling to $10^{-7}$.

To diagnose branch differences under the coupled covariance $\vc$, we apply three tools:
\begin{enumerate}
\item \emph{Schur complement $\Delta\chi^2$ partition.} Splitting any residual vector $\bm{r}=(\bm{r}_R,\bm{r}_S)\tr$ into a target subset $S$ (the 62 light curves in $0.01<z_{\rm HD}<0.015$) and the remaining records $R$ separates total $\chi^2$ into the marginal cost of $R$ and the conditional cost of $S$ given $R$:
\begin{equation}
 \begin{aligned}
 \chi^2 &= \bm{r}_R\tr\vc_{RR}^{-1}\bm{r}_R + (\bm{r}_S-\bm{\mu}_{S|R})\tr\bm{S}_{S|R}^{-1}(\bm{r}_S-\bm{\mu}_{S|R}),\\
 \bm{\mu}_{S|R} &= \vc_{SR}\vc_{RR}^{-1}\bm{r}_R,\\
 \bm{S}_{S|R} &= \vc_{SS}-\vc_{SR}\vc_{RR}^{-1}\vc_{RS}.
 \end{aligned}
\label{eq:schur}
\end{equation}
Comparing the global $A<0$ fit against the best $A>0$ fit reoptimized on the same 1627 light curve likelihood measures the conditional preference of $S$ given $R$ and the branch parameters.
\item \emph{Paired nested null Monte Carlo.} We draw $N_{\rm sim}=2000$ shared correlated constant $M_B$ mocks on $0.01<z_{\rm HD}<0.8$ (1627 light curves, seed \texttt{20261130}) and refit the nested 1412, 1474, and 1627 light curve samples across all three templates. This records spontaneous sign flip rates, two sided shift probabilities $p_2$ for $|\Delta H_0|$, and three template familywise $p_{\rm FWER}$.
\item \emph{Peculiar velocity dispersion inflation.} Every Hubble flow SN in Pantheon+ carries baseline $\sigma_{\rm vpec}=250\;\mathrm{km\,s^{-1}}$ with published magnitude error $\sigma_{{\rm vpec},i}$ (catalog column \texttt{m\_b\_corr\_err\_VPEC}). To test sensitivity to local peculiar velocity weighting on the 1657 light curve sample, we inflate $\sigma_{\rm vpec}$ to $300$, $350$, and $400\;\mathrm{km\,s^{-1}}$ using both a host correlated block increment
\begin{equation}
 \Delta C_{ij}=\delta_{\mathrm{CID}_i,\mathrm{CID}_j}\!\left[\left(\frac{\sigma_{\rm new}}{250}\right)^2-1\right]\sigma_{{\rm vpec},i}\sigma_{{\rm vpec},j}
\label{eq:pv_inflate}
\end{equation}
(sharing additional host galaxy velocity variance across duplicate light curves of the same \texttt{CID}) and a diagonal increment ($\delta_{ij}$).
\end{enumerate}

For descriptive model comparison we report $\mathrm{AIC}=\chi^2_{\min}+2k$ and $\mathrm{BIC}=\chi^2_{\min}+k\ln n$ \cite{aic,bic} ($\Delta k=1$ for R22 linear drift; $\Delta k=2$ for Pantheon+ transitions). Because Pantheon+ includes repeated light curves per SN and off diagonal covariance, we treat $\Delta\mathrm{BIC}$ as a descriptive complexity index (evaluated under both $N_{\rm lc}$ and distinct catalog IDs $N_{\rm CID}$, with $\Delta\mathrm{BIC}=6$ shown in figures only as a reference line). Formal significance rests on the simulation calibrated $p_{\rm scan}$ and $p_{\rm FWER}$. During preparation of this work, generative AI tools assisted with script writing, debugging, and manuscript drafting; all derivations, numerical runs, algebraic checks, and scientific conclusions were executed and verified by the authors (see Declarations).

\section{Results}
\label{sec:results}

\subsection{SH0ES R22 linear drift and Hubble tension implications}

Table~\ref{tab:r22} summarizes the coupled SH0ES R22 comparison. The constant $M_B$ baseline reproduces $H_0=73.04\pm1.01\;\Hunit$ using the published matrix covariance (Riess et al.\ quote $\pm1.04\;\Hunit$ after adding analysis variant dispersion). Adding $\epsilon z$ yields $\epsilon=-0.14\pm0.24\;\mathrm{mag}\,z^{-1}$ and $H_0=72.80\pm1.08\;\Hunit$, reducing $\chi^2$ by $0.37$ ($p=0.545$ for a nested 1 dof test). Using matrix errors alone, the Gaussian separation from Planck ($67.4\pm0.5\;\Hunit$) changes from $5.02\sigma$ to $4.53\sigma$. Both information criteria disfavor the linear extension ($\Delta\mathrm{AIC}=+1.63$, $\Delta\mathrm{BIC}=+7.79$ for $n=3492$ and $+5.50$ for $n_{\rm SN,lc}=354$). The analytic multivariate normal GLS posterior for $(H_0,M_{B,0},\epsilon,b_W,Z_W)$ appears in Appendix \ref{app:r22_posterior} (Fig.~\ref{fig:triangle}).

\begin{table}[tbp]
\centering
\caption{Full covariance SH0ES R22 comparison between constant $M_B$ and linear $M_B(z)=M_{B,0}+\epsilon z$ ($n=3492$, $n_{\rm SN,lc}=354$). The final row gives the $\Delta\chi^2$ penalty within the matrix covariance when $H_0$ is fixed to $67.4\;\Hunit$.}
\label{tab:r22}
\footnotesize
\setlength{\tabcolsep}{3.5pt}
\begin{tabular}{lcc}
\toprule
Quantity & Constant $M_B$ & Linear $M_B(z)$\\
\midrule
$H_0\;(\Hunit)$ & $73.04\pm1.01$ & $72.80\pm1.08$\\
$\epsilon\;(\mathrm{mag}\,z^{-1})$ & $0$ & $-0.14\pm0.24$\\
$\chi^2_{\min}$ / dof & $3552.76$ / $3445$ & $3552.39$ / $3444$\\
$\Delta\mathrm{AIC}$ & $0$ & $+1.63$\\
$\Delta\mathrm{BIC}$ ($n=3492$) & $0$ & $+7.79$\\
$\Delta\mathrm{BIC}$ ($n_{\rm SN,lc}=354$) & $0$ & $+5.50$\\
Fixed $H_0=67.4$: $\epsilon$ / $\Delta\chi^2$ & --- / $34.00$ & $-0.603$ / $26.93$\\
\bottomrule
\end{tabular}
\end{table}

Over the R22 Hubble flow ($0.0233<z_{\rm HD}<0.15$, baseline $\Delta z\simeq0.13$), producing a $0.15\;\mathrm{mag}$ magnitude shift would require $|\epsilon|\gtrsim1.2\;\mathrm{mag}\,z^{-1}$, roughly five times the $1\sigma$ uncertainty ($0.24\;\mathrm{mag}\,z^{-1}$). Profiling the coupled R22 linear model at fixed $H_0=67.4\;\Hunit$ forces $\epsilon=-0.603\;\mathrm{mag}\,z^{-1}$ and incurs $\Delta\chi^2_{67.4}=26.93$ ($5.19\sigma$ within the matrix covariance, compared with $\Delta\chi^2_{67.4}=34.00$ or $5.83\sigma$ for constant $M_B$). Within the coupled R22 ladder, the tested linear drift over $0.0233<z_{\rm HD}<0.15$ therefore cannot bridge the Hubble tension. Probing nonlinear or localized transitions below $z_{\rm HD}=0.0233$ requires the extended Pantheon+ sample.

\begin{figure*}[tp]
\centering
\includegraphics[width=.90\textwidth]{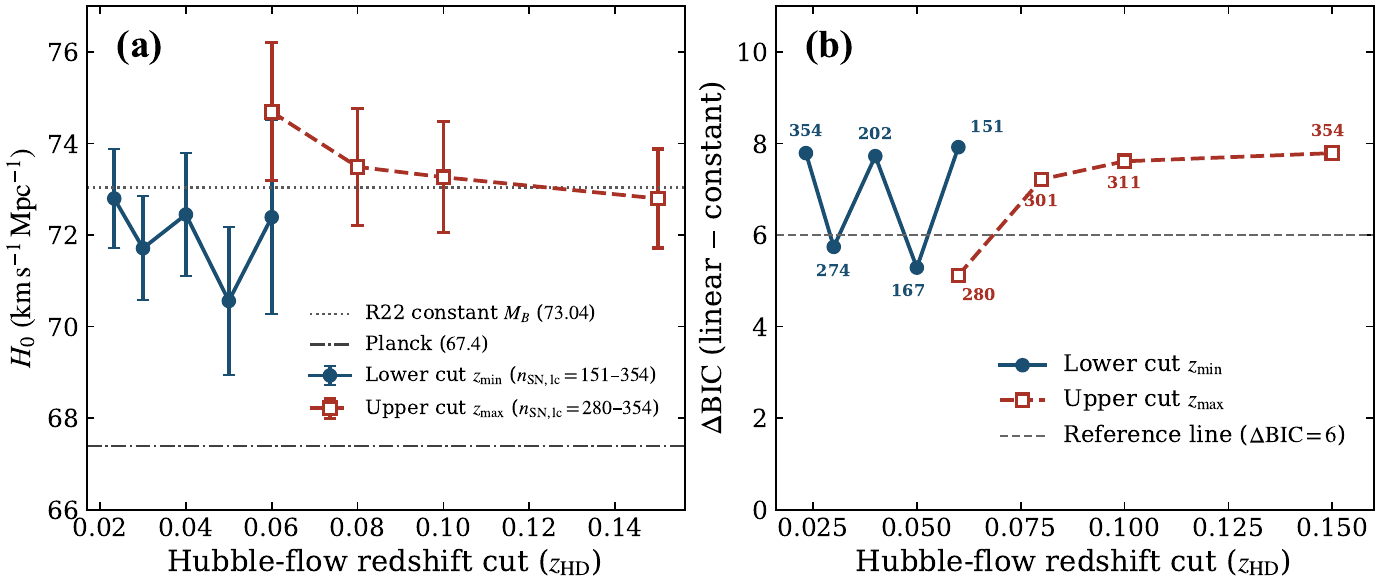}
\caption{Exploratory Hubble flow redshift cut sensitivity of the R22 linear fit. Numbers beside markers in (b) indicate retained SN light curve counts $n_{\rm SN,lc}$; the horizontal dashed line at $\Delta\mathrm{BIC}=6$ is a visual reference line.}
\label{fig:cut}
\end{figure*}

\begin{figure*}[tp]
\centering
\includegraphics[width=.88\textwidth]{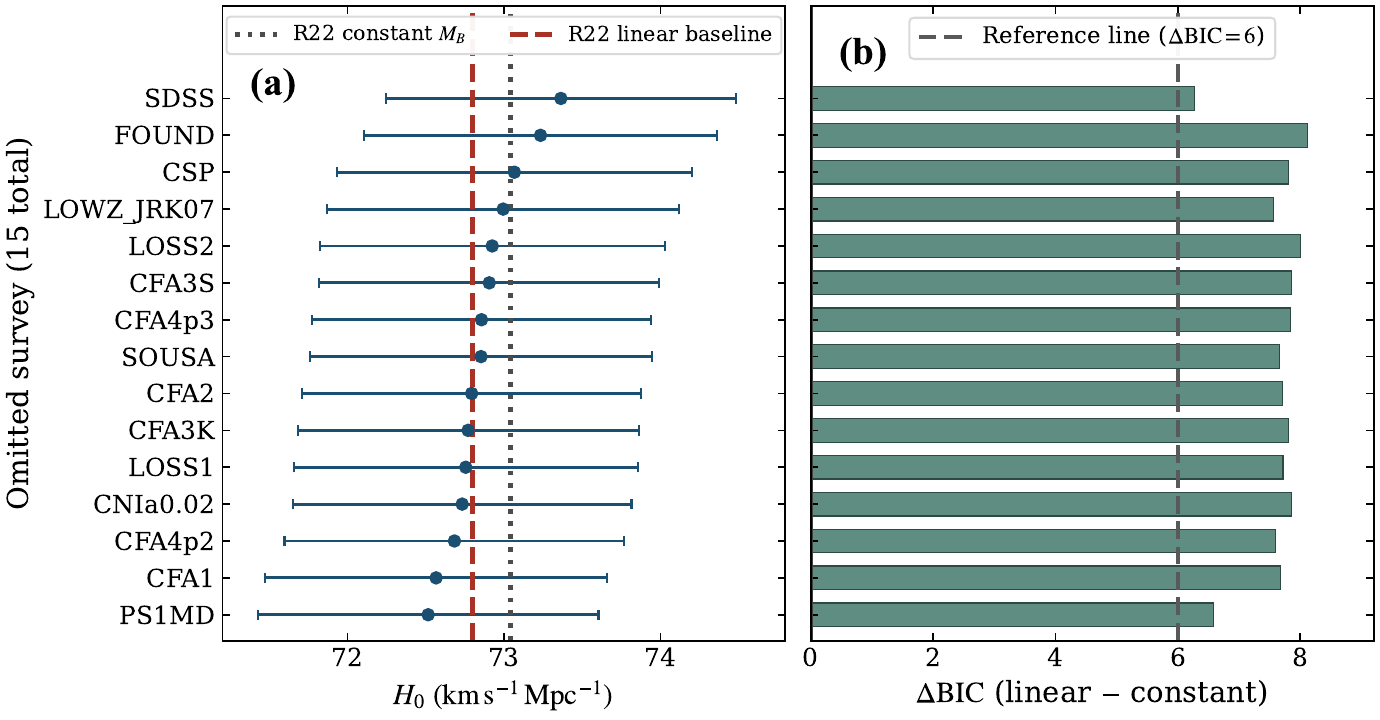}
\caption{Exploratory leave one survey out tests (grouped by Pantheon+ \texttt{IDSURVEY}) across all 15 surveys in the R22 SN sample. All 15 subsets retain $H_0\in[72.51,73.36]\;\Hunit$ and $\Delta\mathrm{BIC}\in[6.27,8.12]$; the dashed line at $\Delta\mathrm{BIC}=6$ is a visual reference line.}
\label{fig:loo}
\end{figure*}

Within the fixed R22 data vector, replacing only the redshift in the evolution column with $z_{\rm CMB}$ or $z_{\rm HEL}$ leaves the fit unchanged ($H_0=72.80\;\Hunit$, $\epsilon=-0.14\;\mathrm{mag}\,z^{-1}$, $\Delta\mathrm{BIC}=+7.79$ and $+7.80$). Across exploratory redshift cuts ($z_{\min}\in[0.0233,0.06]$, $z_{\max}\in[0.06,0.15]$, Fig.~\ref{fig:cut}) and leave one survey out subsets across all 15 \texttt{IDSURVEY} groups in R22 (Fig.~\ref{fig:loo}), $\Delta\mathrm{BIC}$ stays positive throughout ($[+5.12,+8.12]$ for $n=3492$; $[+2.30,+5.61]$ for $n_{\rm SN,lc}$). The largest downward excursion in Fig.~\ref{fig:cut} occurs at $z_{\min}=0.05$ ($n_{\rm SN,lc}=167$, 90 Hubble flow light curves), where the reduced lever arm gives $H_0=70.56\pm1.62\;\Hunit$ and $\epsilon=-0.71\pm0.42\;\mathrm{mag}\,z^{-1}$ ($\Delta\chi^2=2.81$, $p=0.093$, $\Delta\mathrm{BIC}=+5.29$) before returning to $H_0=72.39\pm2.12\;\Hunit$ ($\epsilon=-0.23\pm0.54$, $\Delta\chi^2=0.18$) at $z_{\min}=0.06$. Restricting to $z_{\max}=0.06$ ($n_{\rm SN,lc}=280$) yields an upward fluctuation $\epsilon=+1.84\pm1.06\;\mathrm{mag}\,z^{-1}$ ($H_0=74.69\pm1.51\;\Hunit$, $\Delta\chi^2=3.02$, $\Delta\mathrm{BIC}=+5.12$).

\subsection{Full $H_0$ profiles, continuous $z_{\min}$ scan, and 62 light curve attribution}
\label{sec:shell_attribution}

\begin{figure*}[tp]
\centering
\includegraphics[width=.96\textwidth]{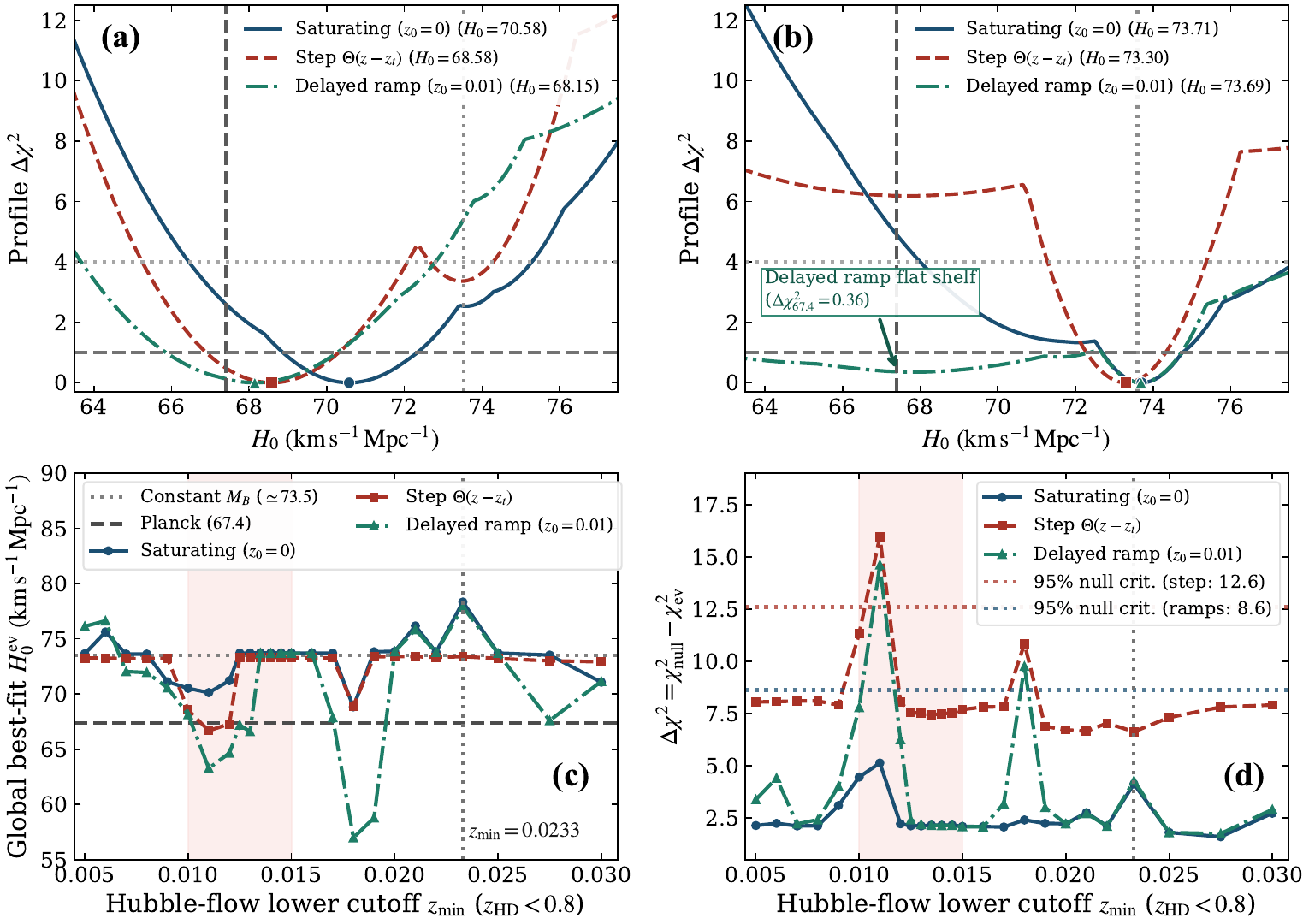}
\caption{Full 1D $H_0$ profile likelihoods and continuous $z_{\min}$ scan ($z_{\rm HD}<0.8$, free $\Omega_m\in[0.05,0.65]$) across all three templates: (a) $\Delta\chi^2(H_0)$ on the released $z_{\rm HD}>0.01$ sample (1657 LCs); (b) $\Delta\chi^2(H_0)$ when the 62 records in $0.01<z_{\rm HD}<0.015$ are omitted (1565 LCs), showing all three global minima near $73.3$ to $73.7\;\Hunit$ alongside the delayed ramp's flat low $H_0$ shelf ($\Delta\chi^2_{67.4}=0.36$); (c) global optimum $H_0^{\rm ev}$ versus continuous cutoff $z_{\min}\in[0.005,0.030]$; (d) fit improvement $\Delta\chi^2(z_{\min})$ compared with the $95\%$ look elsewhere null thresholds.}
\label{fig:profiles_zmin}
\end{figure*}

Figure~\ref{fig:profiles_zmin}a and~\ref{fig:profiles_zmin}b show the full 1D profile likelihood curves $\Delta\chi^2(H_0)$ for all three templates on the released $z_{\rm HD}>0.01$ sample (1657 light curves) and on the subset omitting $0.01<z_{\rm HD}<0.015$ (1565 light curves). On the released sample (Fig.~\ref{fig:profiles_zmin}a), all three templates reach their global minima at low $H_0$: $70.58\;\Hunit$ (saturating), $68.58\;\Hunit$ (step), and $68.15\;\Hunit$ (delayed ramp). The constant $M_B$ value $H_0\simeq73.53\;\Hunit$ stays within $\Delta\chi^2$ of $2.5$ to $5.5$ and forms a secondary minimum for the step template. Omitting the 62 records in $0.01<z_{\rm HD}<0.015$ (Fig.~\ref{fig:profiles_zmin}b) shifts all three global optima into the range $73.30$ to $73.71\;\Hunit$. The full curves also show a feature missed by point optima alone: while the saturating ramp and step disfavor $H_0=67.4\;\Hunit$ by $\Delta\chi^2_{67.4}=4.89$ and $6.19$, the delayed $z_0=0.01$ ramp retains a broad flat shelf extending down to $62.45\;\Hunit$ with $\Delta\chi^2_{67.4}=0.36$.

To map how both the profile improvement and point optima depend on lower boundary selection, Fig.~\ref{fig:profiles_zmin}c and~\ref{fig:profiles_zmin}d scan $z_{\min}$ across 25 values in $[0.005,0.03]$ at fixed $z_{\rm HD}<0.8$ (the released upper bound $z_{\rm HD}\le2.261$ behaves similarly):
\begin{enumerate}
\item Near the reference cutoff ($0.010\le z_{\min}\le0.012$), all three templates place their global optima at low $H_0$. This peaks at $z_{\min}=0.011$, where dropping 8 light curves leaves the step isolating 13 nearby light curves with $H_0=66.68\;\Hunit$ and $\Delta\chi^2=15.96$. Across $0.014\le z_{\min}\le0.016$, all three global optima return to $73.3$ to $73.7\;\Hunit$ and $\Delta\chi^2$ falls to baseline levels ($2.1$ for ramps, $7.5$ to $7.8$ for step).
\item Scanning further reveals secondary low $H_0$ optima triggered by small edge slices. At $z_{\min}=0.018$, all three templates drop to low $H_0$ ($68.84$, $68.91$, and $56.98\;\Hunit$, with $\Delta\chi^2=2.40$, $10.84$, and $9.75$). Moving to $z_{\min}=0.019$ returns the saturating and step optima to $73.83$ and $73.37\;\Hunit$, whereas the delayed ramp still selects $H_0=58.78\;\Hunit$ while its fit improvement drops from $\Delta\chi^2=9.75$ to $3.00$, returning to $73.84\;\Hunit$ at $z_{\min}=0.02$.
\end{enumerate}
Because point optima can jump whenever a few faint supernovae sit near $z_{\min}$, our primary conclusions rest on the full profile shapes and calibrated $\Delta\chi^2$ rather than on individual point optimum shifts.

\begin{table*}[t]
\centering
\caption{Unified comparison across three templates and five nested Pantheon+ samples ($z_{\rm HD}$ baseline, free $\Omega_m\in[0.05,0.65]$). All $\Delta\mathrm{BIC}$ values use $\Delta k=2$ and $N_{\rm lc}$ as a descriptive complexity index (using $N_{\rm CID}$ shifts every entry by $-0.14$ to $-0.20$ with identical signs). Single dataset $p_{\rm scan}\pm\sigma_{\rm MC}$ values use $N_{\rm sim}=3000$ correlated null draws; the released 1657 light curve three template familywise probability is $p_{\rm FWER}=0.126\pm0.007$. Parameter $H_{0}$ in units of $\textrm{km}~\textrm{s}^{-1} \textrm{Mpc}^{-1}$. Full subshell splits and the All 1701 check appear in Appendix \ref{app:secondary}.}
\label{tab:cross_template}
\footnotesize
\setlength{\tabcolsep}{3.0pt}
\resizebox{\linewidth}{!}{%
\begin{tabular}{llccccrrrrr}
\toprule
Sample ($N_{\rm lc}$ / $N_{\rm CID}$) & Template & $H_0^{\rm ev}$ $[H_0]_{\Delta\chi^2\le1}$ & $A\;(\mathrm{mag})$ $[A]_{\Delta\chi^2\le1}$ & $z_t$ & $\Omega_m$ & $\Delta\chi^2$ & $\Delta\chi^2_{67.4}$ & $\Delta\mathrm{AIC}$ & $\Delta\mathrm{BIC}$ & $p_{\rm scan}\pm\sigma_{\rm MC}$\\
\midrule
$0.0233\le z<0.8$ & Saturating & $78.33$ $[75.45,81.50]$ & $+0.175$ $[+0.077,+0.281]$ & 0.0316 & 0.350 & 4.12 & 5.54 & $-0.12$ & $+10.38$ & $0.341\pm0.009$\\
(1412 / 1316) & Step & $73.38$ $[72.40,76.15]$ & $+0.038$ $[+0.023,+0.070]$ & 0.2930 & 0.403 & 6.63 & 5.11 & $-2.63$ & $+7.87$ & $0.525\pm0.009$\\
 & Delayed ($z_0=0.01$) & $77.89$ $[75.30,82.90]$ & $+0.129$ $[+0.059,+0.262]$ & 0.0315 & 0.350 & 4.27 & 2.44 & $-0.27$ & $+10.23$ & $0.338\pm0.009$\\
\addlinespace[2pt]
$+\;(0.010<z<0.015)$ & Saturating & $70.24$ $[68.10,72.10]$ & $-0.143$ $[-0.249,-0.072]$ & 0.0223 & 0.340 & 4.39 & 1.72 & $-0.39$ & $+10.20$ & $0.323\pm0.009$\\
(1474 / 1360) & Step & $68.44$ $[66.80,70.15]$ & $-0.163$ $[-0.209,-0.116]$ & 0.0126 & 0.340 & 11.93 & 0.38 & $-7.93$ & $+2.66$ & $0.064\pm0.004$\\
 & Delayed ($z_0=0.01$) & $67.93$ $[65.80,70.10]$ & $-0.180$ $[-0.245,-0.116]$ & 0.0146 & 0.340 & 8.43 & 0.06 & $-4.43$ & $+6.17$ & $0.040\pm0.004$\\
\addlinespace[2pt]
$0.01<z<0.8$ & Saturating & $70.51$ $[68.85,72.20]$ & $-0.133$ $[-0.200,-0.067]$ & 0.0214 & 0.345 & 4.45 & 2.53 & $-0.45$ & $+10.34$ & $0.298\pm0.008$\\
(1627 / 1479) & Step & $68.54$ $[66.90,70.25]$ & $-0.157$ $[-0.203,-0.111]$ & 0.0126 & 0.348 & 11.32 & 0.46 & $-7.32$ & $+3.47$ & $0.068\pm0.005$\\
 & Delayed ($z_0=0.01$) & $68.13$ $[65.95,70.25]$ & $-0.171$ $[-0.238,-0.109]$ & 0.0146 & 0.348 & 7.79 & 0.12 & $-3.79$ & $+7.00$ & $0.057\pm0.004$\\
\addlinespace[2pt]
$0.015\le z<0.8$ & Saturating & $73.71$ $[72.70,74.75]$ & $+0.050$ $[+0.014,+0.243]$ & 0.3460 & 0.418 & 2.09 & 4.89 & $+1.91$ & $+12.63$ & $0.786\pm0.007$\\
(1565 / 1435) & Step & $73.30$ $[72.30,74.30]$ & $+0.040$ $[+0.026,+0.054]$ & 0.2930 & 0.413 & 7.68 & 6.19 & $-3.68$ & $+7.03$ & $0.377\pm0.009$\\
 & Delayed ($z_0=0.01$) & $73.69$ $[62.45,74.70]$ & $+0.048$ $[-0.363,+0.113]$ & 0.3460 & 0.418 & 2.08 & 0.36 & $+1.92$ & $+12.63$ & $0.788\pm0.007$\\
\addlinespace[2pt]
$z>0.01$ released & Saturating & $70.58$ $[68.90,72.30]$ & $-0.132$ $[-0.198,-0.065]$ & 0.0214 & 0.330 & 4.38 & 2.60 & $-0.38$ & $+10.45$ & $0.347\pm0.009$\\
(1657 / 1509) & Step & $68.58$ $[66.90,70.30]$ & $-0.157$ $[-0.204,-0.111]$ & 0.0126 & 0.333 & 11.33 & 0.48 & $-7.33$ & $+3.50$ & $0.081\pm0.005$\\
 & Delayed ($z_0=0.01$) & $68.15$ $[65.90,70.25]$ & $-0.171$ $[-0.241,-0.110]$ & 0.0146 & 0.333 & 7.85 & 0.13 & $-3.85$ & $+6.98$ & $0.060\pm0.004$\\
\bottomrule
\end{tabular}}
\end{table*}

\begin{figure*}[tp]
\centering
\includegraphics[width=.96\textwidth]{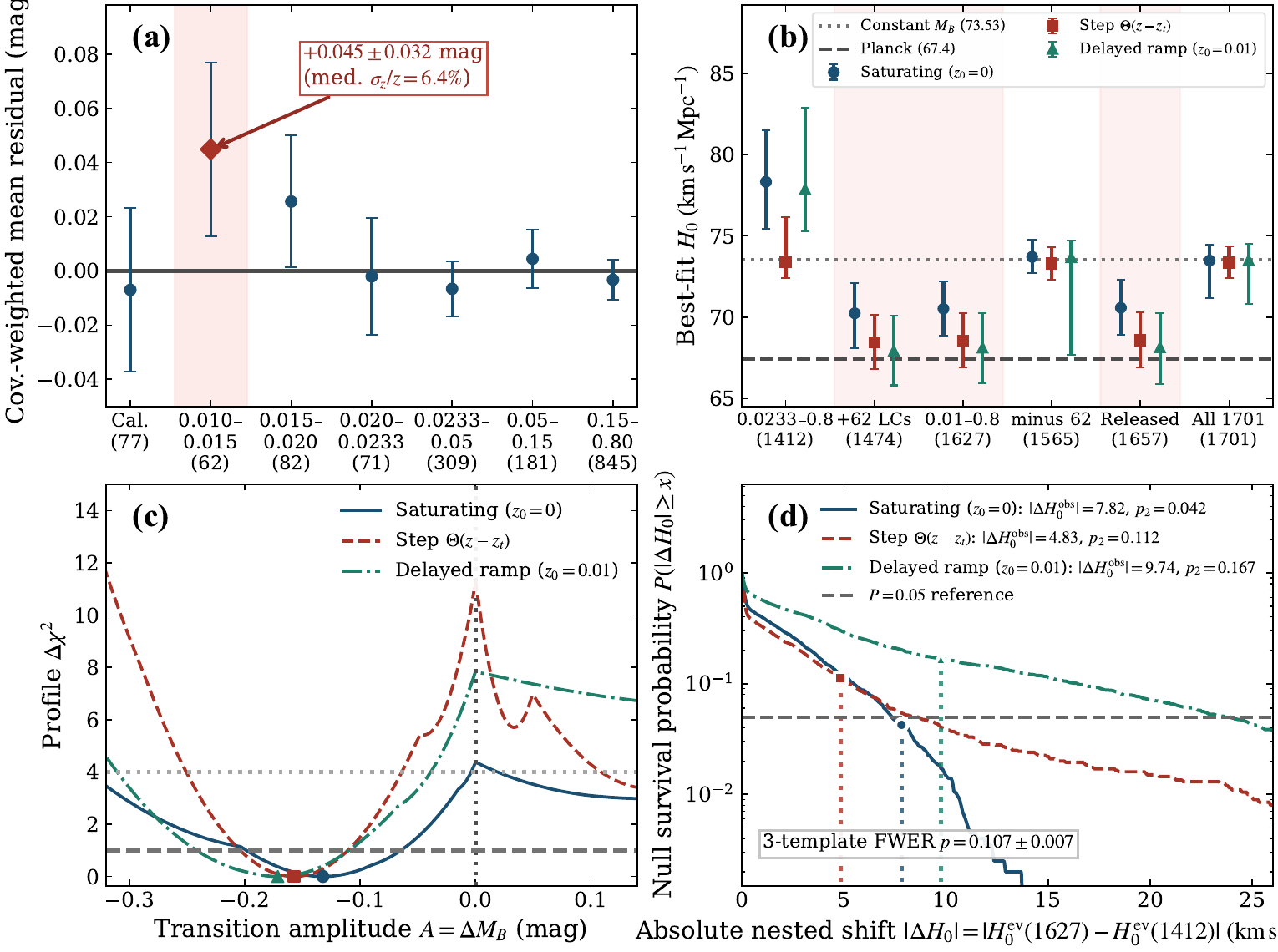}
\caption{Attribution and template comparison of the low $H_0$ branch: (a) covariance weighted mean constant $M_B$ residuals across redshift shells; (b) best fit $H_0$ with $\Delta\chi^2\le1$ intervals across six nested samples for all three templates (shaded columns include the 62 light curves in $0.01<z_{\rm HD}<0.015$; the lower bar of the delayed ramp on ``minus 62'' is capped visually at $-6\;\Hunit$ and spans $[62.45,74.70]\;\Hunit$ in full); (c) profile $\Delta\chi^2(A)$ on the released $z_{\rm HD}>0.01$ sample; (d) empirical survival function $P(|\Delta H_0|\ge x)$ from the paired nested null MC ($N_{\rm sim}=2000$, no truncation) with the three template FWER $p$ value.}
\label{fig:shell_mc}
\end{figure*}

Table~\ref{tab:cross_template} and Fig.~\ref{fig:shell_mc} summarize the unified comparison across the five nested samples (full subshell splits are given in Appendix \ref{app:secondary}, Table~\ref{tab:subshell}). On the released $z_{\rm HD}>0.01$ sample, raw $\Delta\mathrm{AIC}$ is negative across all three templates ($-0.38$, $-7.33$, and $-3.85$) because AIC applies only a fixed $2\Delta k=4$ penalty without correcting for scanning $z_t$. In contrast, $\Delta\mathrm{BIC}$ is positive for every template (from $+3.50$ to $+10.45$ for $N_{\rm lc}$, and from $+3.31$ to $+10.26$ for $N_{\rm CID}$). Parametric look elsewhere calibration yields $p_{\rm scan}=0.347\pm0.009$, $0.081\pm0.005$, and $0.060\pm0.004$, with a three template familywise probability $p_{\rm FWER}=0.126\pm0.007$ on the 2000 shared null draws. In the post hoc 1474 light curve subset, the delayed ramp reaches $p_{\rm scan}=0.040\pm0.004$ without post hoc selection or cross template multiplicity correction.

Five quantitative checks characterize how the 62 light curves in $0.01<z_{\rm HD}<0.015$ (44 \texttt{CID}s, or 43 physical SNe because \texttt{AT2017cfd} and \texttt{2017cfd} appear separately) influence the low $H_0$ branch:

\begin{enumerate}
\item \emph{Schur complement $\Delta\chi^2$ split.} Comparing the global negative amplitude fit ($H_0=70.51$, $\chi^2=1419.763$) against the best positive amplitude fit ($H_0=73.61$, $\chi^2=1422.186$) on 1627 light curves gives a net preference of $\Delta\chi^2=2.424$ ($2.42$). Partitioning $\vc$ via Eq.~(\ref{eq:schur}) shows that the remaining 1565 records favor the positive branch by $\Delta\chi^2=1.421$ ($1386.84$ vs.\ $1385.42$). The conditional term for the 62 records given the rest favors the negative branch by $\Delta\chi^2=3.845$ ($32.92$ vs.\ $36.77$, with $3.845-1.421=2.424$).
\item \emph{Constant $M_B$ fits at $z_{\rm HD}<z_t$ and calibrator ablation.} Because a transition template absorbs the $z_{\rm HD}\ge z_t$ Hubble flow into the plateau parameter $A$, $H_0$ is driven mainly by supernovae at $z_{\rm HD}<z_t$. Table~\ref{tab:nearfield} tests this directly by fitting a pure constant $M_B$ model to the 77 calibrators plus only the Hubble flow light curves with $0.01<z_{\rm HD}<z_{t,\rm best}$ at fixed best fit $\Omega_m$. For the step template ($z_t=0.0126$, 21 Hubble flow light curves / 16 \texttt{CID}s), the constant $M_B$ fit reproduces the full 1657 light curve optimum ($H_0=68.58\pm1.84$ vs.\ $68.58\;\Hunit$). For the delayed ramp (53 light curves / 37 \texttt{CID}s) and saturating ramp (177 light curves / 131 \texttt{CID}s), constant $M_B$ fits give $71.34\pm1.45$ and $72.60\pm1.14\;\Hunit$, with the remaining downward shift coming from the linear slope below $z_t$. In addition, 7 of the 77 calibrators lie at $z_{\rm HD}>0.01$ (up to $z_{\rm HD}=0.01682$). Setting $f_m(z_{\rm cal})=0$ to treat all calibrators as a pure zero point anchor lowers $\Delta\chi^2$ by $1.54$ for the step ($11.33\to9.79$, $H_0=68.58$) and $1.52$ for the delayed ramp ($7.85\to6.33$, $H_0=68.30$). When $f_{\rm sat}(z_{\rm cal})=0$, $f_{\rm sat}(z;z_t)=(z_0/z_t)+[(z_t-z_0)/z_t]f_{\rm Liu}(z;z_t)$ on $z>0.01$ becomes an exact affine combination of the Hubble flow indicator ($g$) and $f_{\rm Liu}$, yielding the same $\Delta\chi^2=6.335$ at $z_t=0.0147$ while shifting $H_0$ to $58.18\;\Hunit$ ($A=-0.511\;\mathrm{mag}$).
\item \emph{Survey and single SN leave one out tests.} On 1627 light curves, omitting each of the 13 \texttt{IDSURVEY} groups in the $0.01<z_{\rm HD}<0.0233$ shell keeps the negative amplitude branch in all 13 refits ($H_0\in[70.10,70.98]\;\Hunit$, $A\in[-0.151,-0.113]\;\mathrm{mag}$). Dropping each of the 44 \texttt{CID}s in $0.01<z_{\rm HD}<0.015$ also retains the negative branch across all 44 refits ($H_0\in[70.29,\allowbreak 70.95]\;\Hunit$). Removing the single highest leverage SN (\texttt{iPTF13ebh}, 2 light curves, $z_{\rm HD}=0.01114$, mean residual $+0.365\;\mathrm{mag}$) shifts $H_0$ only to $70.95\;\Hunit$ ($\Delta\chi^2=3.19$).
\item \emph{Binned residuals, catalog covariates, and sky dipole tests.} Under the 1627 light curve constant $M_B$ fit (Fig.~\ref{fig:shell_mc}a), the covariance weighted mean residual in $0.01<z_{\rm HD}<0.015$ is $+0.045\pm0.032\;\mathrm{mag}$ ($+1.40\sigma$), compared with $+0.026\pm0.024\;\mathrm{mag}$ in $0.015\le z_{\rm HD}<0.020$ and $-0.002\pm0.021\;\mathrm{mag}$ in $0.020\le z_{\rm HD}<0.0233$. Grouping duplicate light curves by unique \texttt{CID} ($44$, $119$, and $253$ \texttt{CID}s in $0.01<z_{\rm HD}<0.015$, $0.015\le z_{\rm HD}<0.0233$, and $0.0233\le z_{\rm HD}<0.05$) reveals sample composition differences relative to $z_{\rm HD}\ge0.0233$: SALT2 stretch $x_1$ is more negative (medians $-0.93$, $-0.71$, and $-0.13$; CID Mann--Whitney $p=0.094$ vs.\ adjacent shell and $p=3\times10^{-4}$ vs.\ $0.0233\le z_{\rm HD}<0.05$), BBC bias corrections are larger ($+0.029$, $+0.018$, and $+0.003\;\mathrm{mag}$; CID $p=0.097$ and $p=1\times10^{-4}$), host stellar mass is lower ($\log_{10}M_\star/M_\odot=9.67$, $10.09$, and $10.20$; CID $p=0.440$ and $p=0.018$), color $c$ shows no shift (CID $p>0.86$), and peculiar velocity error peaks (median $\sigma_{{\rm vpec},i}=0.140$, $0.096$, and $0.062\;\mathrm{mag}$; CID $p<10^{-3}$; median $\texttt{zHDERR}/z_{\rm HD}=6.4\%$ vs.\ $2.8\%$ in $0.0233\le z_{\rm HD}<0.05$). Within the $62\times62$ covariance block, the residuals yield a monopole $+0.048\pm0.032\;\mathrm{mag}$ ($1.49\sigma$) and no significant dipole along the Planck CMB dipole axis ($d_{\rm CMB}=-0.077\pm0.048\;\mathrm{mag}$, $\Delta\chi^2=2.60$, $p=0.107$; Spearman $r=-0.165$, $p=0.201$) or along a free 3D axis ($\Delta\chi^2=3.26$, $\mathrm{dof}=3$, $p=0.353$).
\item \emph{Peculiar velocity dispersion weighting.} Inflating $\sigma_{\rm vpec}$ from $250\;\mathrm{km\,s^{-1}}$ to $300$, $350$, and $400\;\mathrm{km\,s^{-1}}$ via Eq.~(\ref{eq:pv_inflate}) on the 1657 light curve sample lowers $\Delta\chi^2$ across all three templates (Fig.~\ref{fig:power_2d}d). Under \texttt{CID} shared inflation, $\Delta\chi^2$ drops from $4.38$ to $2.00$ (saturating), $11.33$ to $7.08$ (step), and $7.85$ to $4.48$ (delayed ramp). At $\sigma_{\rm vpec}=400\;\mathrm{km\,s^{-1}}$, the step global optimum moves back to $H_0=73.44\;\Hunit$ ($A=+0.146\;\mathrm{mag}$, $z_t=0.974$). Under diagonal inflation, $\Delta\chi^2$ drops similarly ($4.38$ to $2.52$, $11.33$ to $7.05$, and $7.85$ to $5.25$), while the step global minimum remains at $H_0=68.42\;\Hunit$ with its $\Delta\chi^2\le1$ interval widening to $[66.4,74.4]\;\Hunit$.
\end{enumerate}

\begin{table*}[t]
\centering
\caption{Constant $M_B$ fits restricted to $0.01<z_{\rm HD}<z_{t,\rm best}$ and calibrator anchor ablation ($f_m(z_{\rm cal})=0$) on the released $z_{\rm HD}>0.01$ sample (1657 LCs). The $z_{\rm HD}<z_{t,\rm best}$ fits combine the 77 calibrators with only the Hubble flow LCs below $z_{t,\rm best}$ at fixed best fit $\Omega_m$. Parameter $H_{0}$ in units of $\textrm{km}~\textrm{s}^{-1} \textrm{Mpc}^{-1}$.}
\label{tab:nearfield}
\footnotesize
\setlength{\tabcolsep}{4.0pt}
\resizebox{\linewidth}{!}{%
\begin{tabular}{lccccccc}
\toprule
Template & $z_{t,\rm best}$ & Full 1657 $H_0^{\rm ev}$ & Full $\Delta\chi^2$ & Flow $z<z_t$ ($N_{\rm lc}$/$N_{\rm CID}$) & Const-$M_B$ $H_0$ ($z<z_t$) & $f_m(z_{\rm cal})=0$: $H_0^{\rm ev}$ & $f_m(z_{\rm cal})=0$: $\Delta\chi^2$\\
\midrule
Saturating ($z_0=0$) & 0.0214 & 70.58 & 4.38 & 177 / 131 & $72.60\pm1.14$ & $58.18^*$ & $6.33^*$\\
Step $\Theta(z-z_t)$ & 0.0126 & 68.58 & 11.33 & 21 / 16 & $68.58\pm1.84$ & 68.58 & 9.79\\
Delayed ($z_0=0.01$) & 0.0146 & 68.15 & 7.85 & 53 / 37 & $71.34\pm1.45$ & 68.30 & 6.33\\
\bottomrule
\multicolumn{8}{l}{\scriptsize $^*$With $f_{\rm sat}(z_{\rm cal})=0$, $f_{\rm sat}$ on $z>0.01$ is an affine combination of $I_{\rm flow}$ and $f_{\rm Liu}$, giving $\Delta\chi^2=6.335$ at $z_t=0.0147$.}
\end{tabular}}
\end{table*}

\subsection{Paired nested null calibration and familywise error control}
\label{sec:nested_mc}

Figure~\ref{fig:shell_mc}d shows the empirical survival function $P(|\Delta H_0|\ge x)$ from the paired nested constant $M_B$ Monte Carlo ($N_{\rm sim}=2000$, zero truncation). Even under a constant $M_B$ truth, expanding from 1412 to 1627 light curves causes spontaneous amplitude sign flips in $16.7\%$ (saturating), $18.7\%$ (step), and $23.8\%$ (delayed ramp) of realizations (from $12.5\%$ to $19.4\%$ when adding only the 62 records). Two sided shift probabilities $p_2$ for $|\Delta H_0|\ge|\Delta H_0^{\rm obs}|$ on $1412\to1627$ are $0.042\pm0.005$ (saturating, $\Delta H_0^{\rm obs}=-7.82\;\Hunit$), $0.112\pm0.007$ (step, $-4.83\;\Hunit$), and $0.167\pm0.008$ (delayed ramp, $-9.74\;\Hunit$). Calibrating the minimum $p_2$ across all three correlated templates on the shared 2000 draws gives $p_{\rm FWER}=0.107\pm0.007$ for $1412\to1627$ ($0.094\pm0.007$ for $1412\to1474$, and $0.100\pm0.007$ across these six transition and template pairs). This familywise calibration covers only the listed templates and nested sample pairs, not selection across the 25 exploratory $z_{\min}$ cutoffs in Fig.~\ref{fig:profiles_zmin}c and~\ref{fig:profiles_zmin}d. Large branch shifts and sign flips thus occur often under correlated constant $M_B$ noise.

\subsection{Injection and recovery detection power benchmarks}
\label{sec:power}

\begin{figure*}[tp]
\centering
\includegraphics[width=.96\textwidth]{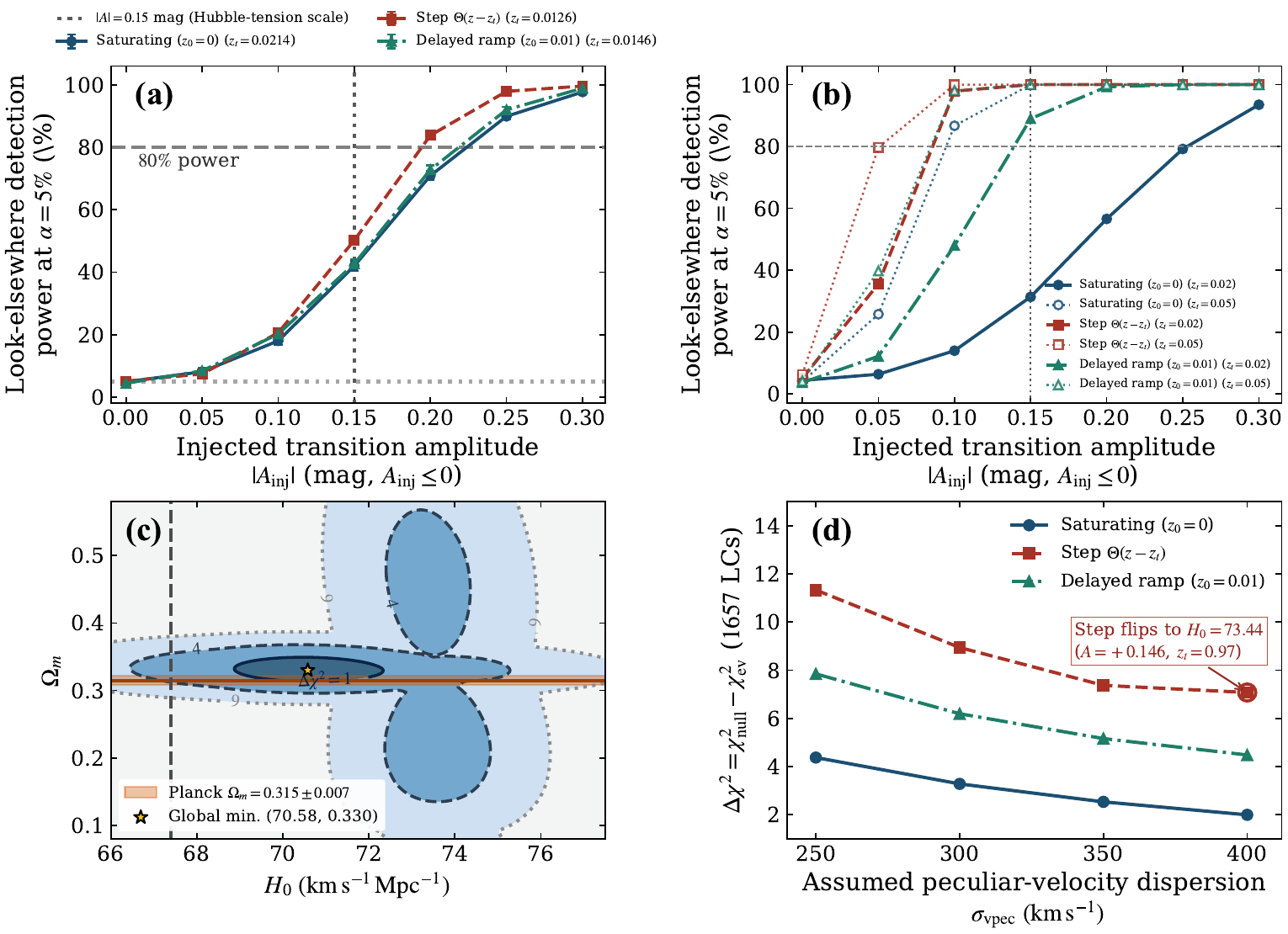}
\caption{Detection power benchmarks, $(H_0,\Omega_m)$ geometry, and peculiar velocity sensitivity on the released $z_{\rm HD}>0.01$ sample (1657 LCs): (a) look elsewhere detection power ($\alpha=5\%$) versus $|A_{\rm inj}|$ at each template's observed $z_{t,\rm best}$; (b) detection power at low redshift benchmarks $z_t=0.02$ and $z_t=0.05$; (c) 2D profile $\Delta\chi^2(H_0,\Omega_m)$ contours ($\Delta\chi^2=1,4,9$) for the saturating ramp with the Planck $\Omega_m$ band; (d) drop in $\Delta\chi^2$ as \texttt{CID} shared $\sigma_{\rm vpec}$ is inflated from $250$ to $400\;\mathrm{km\,s^{-1}}$, where the step flips back to $H_0=73.44\;\Hunit$.}
\label{fig:power_2d}
\end{figure*}

A null detection alone does not measure sensitivity to a genuine transition. Figure~\ref{fig:power_2d}a, Fig.~\ref{fig:power_2d}b, and Table~\ref{tab:power} report look elsewhere calibrated detection power at $\alpha=5\%$ across representative $z_t$ benchmarks on the 1657 light curve sample ($N_{\rm null}=2000$; $N_{\rm inj}=1000$ per point). The $95\%$ null critical thresholds are $T_{\rm crit,95\%}=8.65$ (saturating; median null $\Delta\chi^2=3.59$), $12.59$ (step; median $6.98$), and $8.59$ (delayed ramp; median $3.53$).

\begin{table*}[t]
\centering
\caption{Injection and recovery detection power at the $\alpha=5\%$ look elsewhere threshold on the released $z_{\rm HD}>0.01$ sample (1657 LCs, free $\Omega_m\in[0.05,0.65]$, $N_{\rm null}=2000$, $N_{\rm inj}=1000$ per point; binomial MC SE $\le1.6\%$). Low $z_t$ benchmarks show power at $A_{\rm inj}=-0.10$, $-0.15$, and $-0.20\;\mathrm{mag}$ alongside $|A|_{80\%}$ and $|A|_{95\%}$; high $z_t$ benchmarks ($z_t=0.50,1.00$) evaluate $A_{\rm inj}=-0.15\;\mathrm{mag}$.}
\label{tab:power}
\footnotesize
\setlength{\tabcolsep}{4.0pt}
\begin{tabular}{llccccc}
\toprule
Template ($T_{\rm crit,95\%}$) & Injected $z_t$ & $P(-0.10)$ & $P(-0.15)$ & $P(-0.20)$ & $|A|_{80\%}$ (mag) & $|A|_{95\%}$ (mag)\\
\midrule
Saturating (8.65) & $0.0214$ (obs.\ best) & $18.0\%$ & $42.0\%$ & $70.9\%$ & 0.224 & 0.283\\
 & $0.0200$ (benchmark) & $14.0\%$ & $31.4\%$ & $56.6\%$ & 0.253 & $>0.30$\\
 & $0.0500$ (benchmark) & $86.5\%$ & $100.0\%$ & $100.0\%$ & 0.094 & 0.131\\
 & $0.5000$ / $1.0000$ (high $z_t$) & --- & $48.1\%$ / $6.7\%$ & --- & --- & ---\\
\addlinespace[2pt]
Step (12.59) & $0.0126$ (obs.\ best) & $20.1\%$ & $50.2\%$ & $83.8\%$ & 0.194 & 0.240\\
 & $0.0200$ (benchmark) & $97.6\%$ & $100.0\%$ & $100.0\%$ & 0.086 & 0.098\\
 & $0.0500$ (benchmark) & $100.0\%$ & $100.0\%$ & $100.0\%$ & 0.051 & 0.088\\
 & $0.5000$ / $1.0000$ (high $z_t$) & --- & $100.0\%$ / $36.7\%$ & --- & --- & ---\\
\addlinespace[2pt]
Delayed $z_0=0.01$ (8.59) & $0.0146$ (obs.\ best) & $19.9\%$ & $42.7\%$ & $72.8\%$ & 0.219 & 0.272\\
 & $0.0200$ (benchmark) & $47.9\%$ & $89.0\%$ & $99.3\%$ & 0.139 & 0.179\\
 & $0.0500$ (benchmark) & $99.8\%$ & $100.0\%$ & $100.0\%$ & 0.084 & 0.097\\
 & $0.5000$ / $1.0000$ (high $z_t$) & --- & $47.0\%$ / $6.9\%$ & --- & --- & ---\\
\bottomrule
\end{tabular}
\end{table*}

Detection power varies nonmonotonically with $z_t$:
\begin{itemize}
\item \emph{Observed low $z_t$ optima ($0.0126\le z_t\le0.0214$).} For $A_{\rm inj}=-0.15\;\mathrm{mag}$, detection power is only $42.0\%\pm1.6\%$ (saturating), $50.2\%\pm1.6\%$ (step), and $42.7\%\pm1.6\%$ (delayed ramp), because the look elsewhere trial factor competes with the small sample below $z_t$. Reaching $80\%$ power requires $|A|\ge0.194$ to $0.224\;\mathrm{mag}$, and $95\%$ power requires $0.240$ to $0.283\;\mathrm{mag}$.
\item \emph{Intermediate benchmark ($z_t=0.05$).} At $z_t=0.05$, a $-0.15\;\mathrm{mag}$ transition is detected in $100.0\%$ of mocks across all three templates, with $80\%$ power reached at $|A|=0.051$ to $0.094\;\mathrm{mag}$. At $z_t=0.02$, the step reaches $100.0\%$ ($|A|_{80\%}=0.086\;\mathrm{mag}$) and the delayed ramp reaches $89.0\%$ ($|A|_{80\%}=0.139\;\mathrm{mag}$), while the saturating ramp remains at $31.4\%$.
\item \emph{High redshift benchmarks ($z_t=0.50$ and $z_t=1.00$).} Power declines again at higher $z_t$. At $z_t=0.50$ and $A_{\rm inj}=-0.15\;\mathrm{mag}$, power drops to $48.1\%\pm1.6\%$ (saturating) and $47.0\%\pm1.6\%$ (delayed ramp), while remaining $100.0\%$ for the step. At $z_t=1.00$, power falls to $6.7\%\pm0.8\%$ (saturating), $36.7\%\pm1.5\%$ (step), and $6.9\%\pm0.8\%$ (delayed ramp) as $A$ couples with free $\Omega_m$ and high redshift counts decrease.
\end{itemize}
These tests therefore quantify detection power at specific $(A,z_t)$ benchmarks rather than constructing a calibrated exclusion region across the full $(A,z_t)$ plane.

\subsection{External $\Omega_m$ priors and 2D $(H_0,\Omega_m)$ geometry}
\label{sec:priors}

Table~\ref{tab:priors} and Fig.~\ref{fig:power_2d}c examine the coupling between $(H_0,\Omega_m)$ and the saturating template. On the released $z_{\rm HD}>0.01$ sample (Fig.~\ref{fig:power_2d}c), the $\Delta\chi^2\le1$ contour forms an elongated island around $(70.58,0.330)$ crossing the Planck $\Omega_m=0.315\pm0.007$ band. A vertical $\Delta\chi^2\le4$ ridge also extends across $\Omega_m\in[0.10,0.56]$ near $H_0\simeq73.5\;\Hunit$. At $z_t\gtrsim0.3$, the evolution amplitude $A$ couples with the high redshift curvature set by $\Omega_m$, while $H_0$ stays near its constant $M_B$ value. Imposing Planck ($\Omega_m=0.315\pm0.007$) or broad ($\Omega_m=0.315\pm0.015$) priors barely moves the low $z_t$ optimum ($H_0=70.65$ and $70.62\;\Hunit$, $p_{\rm scan}=0.270$ and $0.265$). At fixed $\Omega_m=0.30$ on $0.01<z_{\rm HD}<0.8$ (1627 light curves), the high $z_t$ branch ($H_0=73.53$, $z_t=0.797$) lies $\Delta\chi^2=1.44$ below the low $z_t$ local minimum ($H_0=70.77$). Adding the 30 records at $z_{\rm HD}\ge0.8$ in the 1657 light curve sample restores the low $z_t$ optimum ($H_0=70.75$) by $\Delta\chi^2=0.52$. The multimodal 2D geometry on All 1701 and the fixed covariance $z_{\rm CMB}$ substitution check appear in Appendix \ref{app:secondary}.

\begin{table*}[t]
\centering
\caption{External $\Omega_m$ prior sensitivity for the saturating template ($z_0=0$, baseline $z_{\rm HD}$) on the primary $z_{\rm HD}>0.01$ samples. Parameter $H_{0}$ in units of $\textrm{km}~\textrm{s}^{-1} \textrm{Mpc}^{-1}$. All 1701 prior checks are listed in Appendix \ref{app:secondary} (Table~\ref{tab:subshell}).}
\label{tab:priors}
\footnotesize
\setlength{\tabcolsep}{3.5pt}
\resizebox{\linewidth}{!}{%
\begin{tabular}{llccccrrr}
\toprule
Sample & $\Omega_m$ treatment & $H_0^{\rm ev}$ $[H_0]_{\Delta\chi^2\le1}$ & $A\;(\mathrm{mag})$ $[A]_{\Delta\chi^2\le1}$ & $z_t$ & $\Omega_m$ & $\Delta\chi^2$ & $\Delta\chi^2_{67.4}$ & $p_{\rm scan}\pm\sigma_{\rm MC}$\\
\midrule
$0.01<z<0.8$ & Free $[0.05,0.65]$ & $70.51$ $[68.85,72.20]$ & $-0.133$ $[-0.200,-0.067]$ & 0.0214 & 0.345 & 4.45 & 2.53 & $0.298\pm0.008$\\
(1627 / 1479) & Planck ($0.315\pm0.007$) & $70.67$ $[69.00,72.45]$ & $-0.135$ $[-0.200,-0.066]$ & 0.0214 & 0.318 & 4.54 & 2.91 & $0.253\pm0.008$\\
 & Broad ($0.315\pm0.015$) & $70.61$ $[68.95,72.40]$ & $-0.134$ $[-0.200,-0.066]$ & 0.0214 & 0.328 & 4.51 & 2.78 & $0.256\pm0.008$\\
 & Fixed $\Omega_m=0.30$ & $73.53$ $[72.55,74.55]$ & $-0.054$ $[-0.076,-0.030]$ & 0.7966 & 0.300 & 6.03 & 4.60 & $0.128\pm0.006$\\
\addlinespace[2pt]
$z>0.01$ released & Free $[0.05,0.65]$ & $70.58$ $[68.90,72.30]$ & $-0.132$ $[-0.198,-0.065]$ & 0.0214 & 0.330 & 4.38 & 2.60 & $0.347\pm0.009$\\
(1657 / 1509) & Planck ($0.315\pm0.007$) & $70.65$ $[69.00,72.40]$ & $-0.133$ $[-0.199,-0.065]$ & 0.0214 & 0.318 & 4.45 & 2.81 & $0.270\pm0.008$\\
 & Broad ($0.315\pm0.015$) & $70.62$ $[68.95,72.40]$ & $-0.133$ $[-0.198,-0.065]$ & 0.0214 & 0.323 & 4.42 & 2.74 & $0.265\pm0.008$\\
 & Fixed $\Omega_m=0.30$ & $70.75$ $[69.10,74.20]$ & $-0.134$ $[-0.199,-0.020]$ & 0.0214 & 0.300 & 4.53 & 3.06 & $0.259\pm0.008$\\
\bottomrule
\end{tabular}}
\end{table*}

\section{Discussion}
\label{sec:discussion}
What is the origin of the apparent luminosity step suggested by the 62 light curves in the redshift range 0.01? The flat $\Lambda$CDM lookback time over $0.0126\le z_t\le0.0214$ is only $0.17$–$0.29\;\mathrm{Gyr}$, making an abrupt shift of $-0.17$ to $-0.13\;\mathrm{mag}$ within $\lesssim0.3\;\mathrm{Gyr}$, followed by a nearly flat plateau extending to $z\simeq2.3$. From an astrophysical perspective, it is difficult to reconcile with gradual changes in stellar populations or progenitor ages, which typically operate over gigayear timescales \cite{kang2020,rose2020}. However, a late-time gravitational transition remains a viable possibility despite this short timescale, as phenomenological models involving a rapid change in $G_{\rm eff}$ near $z_t\simeq0.01$ explicitly predict corresponding changes in the Chandrasekhar mass and SN Ia absolute magnitude \cite{marra2021}.

The empirical evidence for such a transition in Pantheon+ is nevertheless limited. After accounting for the look-elsewhere effect and three-template calibration, the released sample yields $p_{\rm FWER}=0.126$, with a positive descriptive $\Delta\mathrm{BIC}$. Moreover, the step optimum can be reproduced by a constant-$M_B$ fit to just 21 Hubble-flow light curves (16 \texttt{CID}s) below $z_t=0.0126$, while setting $f_m(z_{\rm cal})=0$ reduces the step $\Delta\chi^2$ by $1.54$. The inferred significance is also sensitive to the treatment of peculiar-velocity uncertainties: increasing $\sigma_{\rm vpec}$ from $250$ to $400\;\mathrm{km\,s^{-1}}$ reduces the step $\Delta\chi^2$ from $11.33$ to $7.08$, either shifting the global optimum to $73.44\;\Hunit$ under \texttt{CID}-shared inflation or broadening its $\Delta\chi^2\le1$ interval to $[66.4,74.4]\;\Hunit$ under diagonal inflation. In addition, injection benchmarks indicate only $50\%$ detection power at $z_t=0.0126$, implying that the current data could not  exclude a local $-0.15\;\mathrm{mag}$ step.

The sensitivity to peculiar-velocity uncertainties also motivates examining the composition and statistical properties of the nearby sample. The 62 light-curve residuals show no significant CMB-aligned or freely fitted three-dimensional sky dipole ($p=0.107$ and $0.353$, respectively). This disfavors a simple bulk-flow dipole as the explanation for the offset. Notably, this redshift shell has the largest peculiar-velocity uncertainties ($\sigma_{{\rm vpec},i}=0.140\;\mathrm{mag}$ and $\sigma_z/z=6.4\%$). It also exhibits clear differences in stretch and BBC properties relative to the $z_{\rm HD}\ge0.0233$ sample ($p\le3\times10^{-4}$ for CID comparisons), with weaker differences relative to $0.015\le z_{\rm HD}<0.0233$ ($p\simeq0.09$–$0.10$). Together with the substantial sensitivity of $\Delta\chi^2$ to $\sigma_{\rm vpec}$ and the $16.7\%$–$23.8\%$ spontaneous sign-flip rate under a constant-$M_B$ model, these findings indicate that the apparent local step is highly sensitive to nearby sample composition and covariance weighting. Thus, while a late-time gravitational transition remains a phenomenologically viable possibility, the present Pantheon+ evidence is not sufficiently robust to distinguish it from effects associated with the composition and statistical weighting of the nearby supernova sample.

\begin{table*}[t]
\centering
\caption{Methodological comparison with prior SH0ES and Pantheon+ supernova absolute magnitude transition studies.}
\label{tab:lit_comp}
\footnotesize
\setlength{\tabcolsep}{3.0pt}
\resizebox{\linewidth}{!}{%
\begin{tabular}{p{2.9cm}p{2.9cm}p{2.9cm}p{2.8cm}p{3.6cm}}
\toprule
Dimension & Perivolaropoulos \& Skara \cite{perivolaropoulos2022} & Perivolaropoulos \& Skara \cite{perivolaropoulos2023} & Liu et al.\ \cite{transition} & This work\\
\midrule
R22 3492 eq.\ matrix & Step transitions across SH0ES parameters & Pantheon+ subset & $M_B$ prior & Full cov.\ linear $M_B(z)$ + cut and 15 survey LOO\\
Calibrator rung & Via R22 matrix & Explicit calibrator rung & External $M_B$ prior & Explicit 77 LC \texttt{CEPH\_DIST} + $f_m(z_{\rm cal})=0$ test\\
Templates & Abrupt step & Abrupt step & Step \& $z_0=0.01$ ramp & Unified comparison: saturating, step, $z_0=0.01$ ramp\\
Significance \& power & Asymptotic $\Delta\chi^2$/AIC & MC / split checks & AIC/BIC comparison & Look elsewhere $p_{\rm scan}$, 3 template FWER, injection power\\
Nearby shell checks & --- & Low $z$ homogeneity cuts & $z_{\rm HD}/z_{\rm CMB}$ residuals & Continuous $z_{\min}$, Schur split, $z<z_t$, LOO, covariates, $\sigma_{\rm vpec}$\\
\bottomrule
\end{tabular}}
\end{table*}

To better understand our findings, we compare our results with previous studies of luminosity transitions in the Pantheon+ sample, as summarized in Table~\ref{tab:lit_comp}. For monotonic drift, our R22 constraint ($\epsilon=-0.14\pm0.24\;\mathrm{mag}\,z^{-1}$) agrees with null bounds from SNe Ia combined with strong lenses ($\epsilon=-0.04^{+0.36}_{-0.34}$) \cite{hu2023prd} and galaxy clusters plus DESI BAO ($\epsilon=-0.18^{+0.72}_{-0.57}$) \cite{hu2026aa_cddr}. For localized transitions, our unified comparison explains why step and $z_0=0.01$ ramp analyses \cite{perivolaropoulos2022,perivolaropoulos2023,transition} obtain larger raw $\Delta\chi^2$ ($7.8$ to $11.3$) and negative $\Delta\mathrm{AIC}$ ($-7.33$ to $-3.85$) than a $z_0=0$ saturating ramp ($\Delta\chi^2=4.38$, $\Delta\mathrm{AIC}=-0.38$). Starting the transition at $z\ge0.01$ places the offset inside the 62 light curve $0.01<z_{\rm HD}<0.015$ shell, and gains about $1.5$ in $\Delta\chi^2$ by cutting across the highest redshift Cepheid calibrators. The apparent tension between $\Delta\mathrm{AIC}<0$ and $p_{\rm scan}>0.05$ has a clear statistical reason: under constant $M_B$, scanning $z_t$ across the redshift grid gives a median null $\Delta\chi^2$ of $6.98$ for the step ($3.53$ to $3.59$ for the ramps), already above the fixed AIC penalty $2\Delta k=4$. Naive $\Delta\mathrm{AIC}$ therefore overstates preference when $z_t$ is searched over a wide range. We therefore treat $\Delta\mathrm{BIC}$ as a descriptive complexity index and rely on simulation-calibrated $p_{\rm scan}$ and $p_{\rm FWER}$ for statistical significance.

These comparisons provide a broader context for interpreting our results and motivate a careful consideration of the methodological assumptions and limitations underlying our analysis. Three methodological boundaries apply to our analysis. First, we test parametric $M_B(z)$ functions rather than independent redshift binned estimates of $M_B$; as shown by our 2D $(H_0,\Omega_m)$ contours and $z_{\rm HD}<z_t$ fits, added evolution parameters couple with $H_0$, $M_{B,0}$, and $\Omega_m$ and need not isolate physical luminosity evolution. Second, holding fixed the published \texttt{m\_b\_corr}, BBC bias corrections, and \texttt{STAT+SYS} covariance makes all Pantheon+ fits conditional residual tests rather than self consistent re-standardizations under an evolving SN Ia model. In addition, because Pantheon+ excludes $z_{\rm HD}\le0.01$ to limit peculiar velocity systematics, restoring those 44 light curves (All 1701) and substituting $z_{\rm CMB}$ at fixed covariance are treated as secondary diagnostics in Appendix \ref{app:secondary}.

\section{Conclusion}
\label{sec:conclusion}

In this paper, we have conducted a systematic test of the phenomenological redshift dependence of $M_B$. We use the public SH0ES R22 distance-ladder matrices and Pantheon+ likelihood products. For the 3492-equation R22 matrix, a linear $M_B(z)$ model yields $\epsilon=-0.14\pm0.24\;\mathrm{mag}\,z^{-1}$ and $H_0=72.80\pm1.08\;\Hunit$. The improvement over constant $M_B$ is not supported by AIC or BIC. This conclusion remains stable across different redshift cuts and leave-one-survey-out tests. Fixing $H_0=67.4\;\Hunit$ also produces a substantial increase in $\chi^2$.

Our transition-template analysis reveals strong sensitivity to the nearby sample. The low-$H_0$ global optima across all three templates depend strongly on 62 light curves in $0.01<z_{\rm HD}<0.015$. Their influence is also evident in the conditional $\Delta\chi^2$ decomposition and the low-redshift subsample fits. Removing the calibration contribution further reduces the preference for transition models. In addition, increasing the assumed peculiar-velocity uncertainties weakens the transition signals and shifts the step-model optimum toward higher $H_0$. These results highlight the importance of nearby-sample selection and velocity-error modeling.

Overall, we find no statistically significant evidence for redshift-dependent $M_B$ within the adopted SH0ES and Pantheon+ likelihoods. Although some transition models yield low-$H_0$ solutions, their statistical support remains limited. The look-elsewhere tests and paired null simulations do not establish a significant detection. Injection-and-recovery tests also show limited detection power at the observed best-fit transition scales. Therefore, caution is warranted when invoking supernova luminosity evolution to explain the Hubble tension.

{\bf Acknowledgments}
This work is supported by the National Natural Science Foundation of China (Grant No.~12563004), the Yunnan Provincial Science and Technology Department (Grant No.~202501BA070001-064), the Yunnan Basic Research Projects (Grant No.~202501AT070439), the Fundamental Research Funds for the Central Universities (No. xzy012026061), Project funded by China Postdoctoral Science Foundation (No. 2026M793512) and the Local Universities Joint Special Project -- General Project (Grant No.~202301A0070247) under the Basic Research Program.

\section*{Data Availability Statement}
All analyses use exclusively the public Pantheon+SH0ES DataRelease (commit \texttt{c447f0fe}) available at \url{https://github.com/PantheonPlusSH0ES/DataRelease}. Derived summary tables, injection and recovery grids, continuous $z_{\min}$ scans, Monte Carlo archives, and fixed version analysis inputs required to reproduce both figures and numerical runs are provided in the supplementary material.

\section*{Code Availability}
The baseline SH0ES and Pantheon+ reproduction pipeline is openly available at \url{https://github.com/HUJIAN0000/sh0es-pantheon-sn-evolution}. The complete manuscript specific diagnostic, Monte Carlo, injection and recovery, R22 Table~\ref{tab:r22}, and figure generation scripts (CPU only Python~3 / NumPy / SciPy / Pandas / Astropy / Matplotlib; fixed seeds \texttt{20261122} and \texttt{20261130}) are provided as supplementary material with command line instructions and will be archived with a persistent Zenodo DOI upon acceptance.

\section*{Declarations}
\noindent\textbf{Competing interests.} The authors declare no competing interests.

\appendix
\section{Analytic SH0ES R22 linear drift posterior}
\label{app:r22_posterior}

\begin{figure*}[tp]
\centering
\includegraphics[width=.62\textwidth]{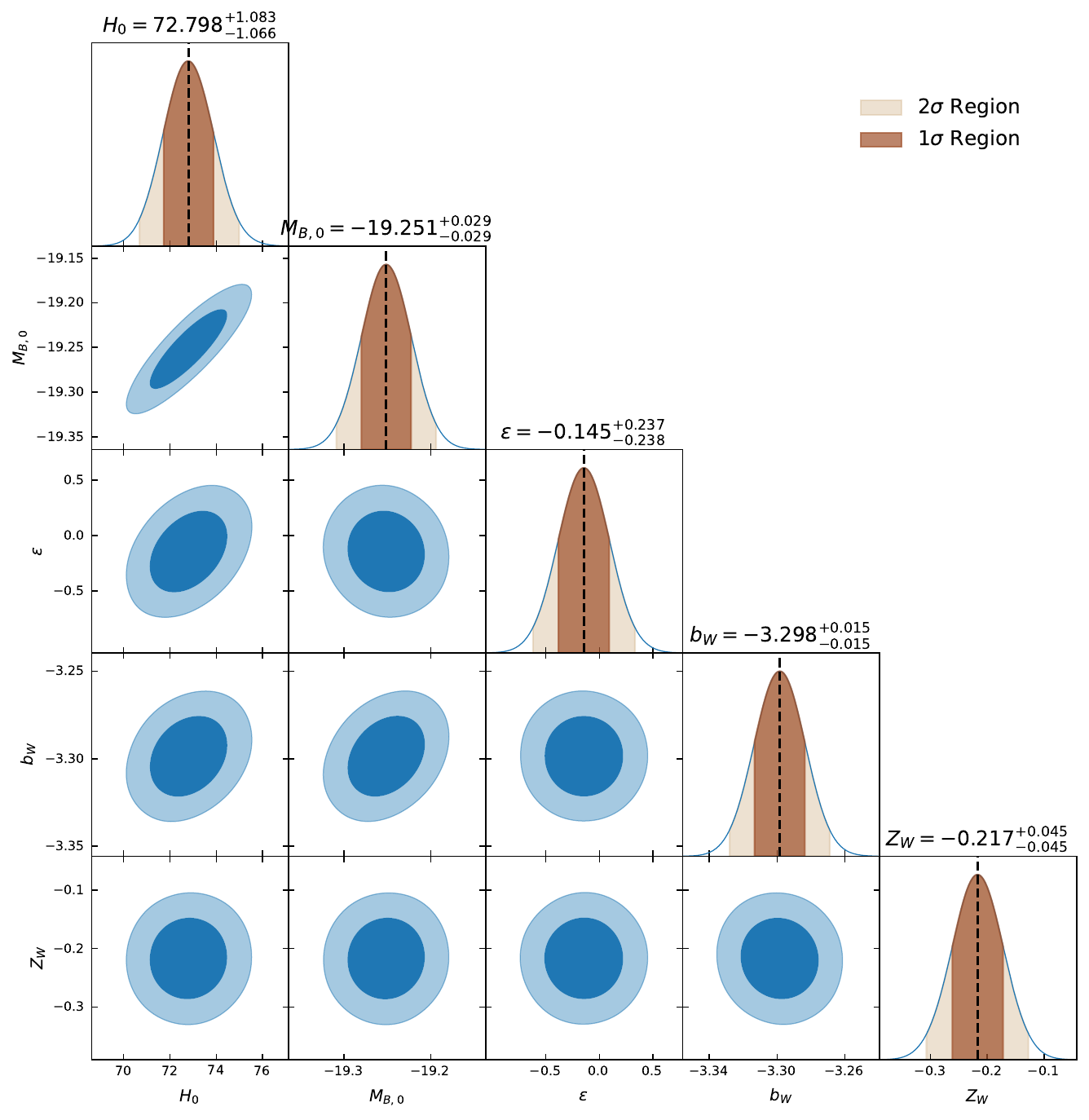}
\caption{Analytic Gaussian GLS posterior for $H_0$ (\Hunit), $M_{B,0}$ (mag), $\epsilon$ ($\mathrm{mag}\,z^{-1}$), restored Cepheid slope $b_W=\theta_{42}-3.285$, and metallicity slope $Z_W$ in the R22 linear fit, rendered from 60,000 draws with GetDist \cite{lewis2019}.}
\label{fig:triangle}
\end{figure*}

Figure~\ref{fig:triangle} displays the analytic multivariate normal GLS posterior for $(H_0,M_{B,0},\epsilon,b_W,Z_W)$ from Eq.~(\ref{eq:gls}) on the coupled 3492 equation SH0ES R22 system, rendered from 60,000 draws using GetDist \cite{lewis2019}. The mild correlation between $H_0$ and $\epsilon$ widens $\sigma(H_0)$ from $1.01$ to $1.08\;\Hunit$ while leaving the Cepheid slope ($b_W$) and metallicity ($Z_W$) parameters nearly unchanged.

\section{Subshell breakdown and secondary boundary diagnostics}
\label{app:secondary}

\begin{figure*}[tp]
\centering
\includegraphics[width=.96\textwidth]{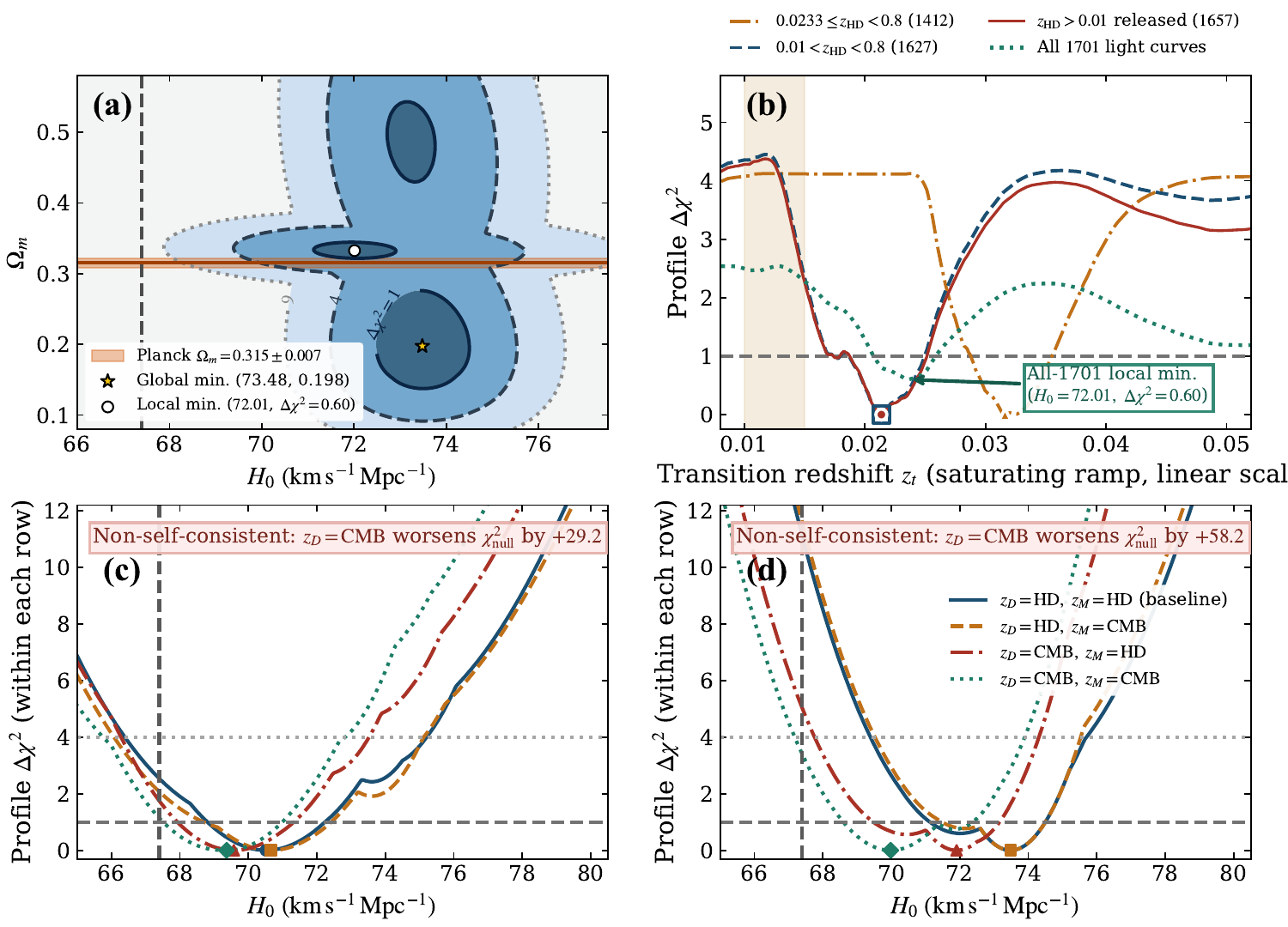}
\caption{Secondary boundary and fixed covariance redshift substitution diagnostics (saturating template, free $\Omega_m$): (a) 2D $(H_0,\Omega_m)$ profile contours on All 1701 showing three disconnected $\Delta\chi^2\le1$ islands; (b) linear scale zoom over $0.008\le z_t\le0.052$ across four nested selections (hollow blue square marks 1627 LCs around the filled red dot for 1657 LCs); (c) and (d) fixed covariance $z_{\rm CMB}$ substitution profiles on 1627 LCs and All 1701, where substituting $z_D=z_{\rm CMB}$ worsens $\chi^2_{\rm null}$ by $+29.2$ and $+58.2$.}
\label{fig:app_frames}
\end{figure*}

This appendix collects the complete subshell partition of $0.01<z_{\rm HD}<0.0233$ (Table~\ref{tab:subshell}) together with two secondary boundary checks excluded from the primary Pantheon+ inference: (i) restoring the 44 noncalibrator light curves at $z_{\rm HD}\le0.01$ (All 1701), where peculiar velocities dominate; and (ii) substituting $z_{\rm CMB}$ into the distance integral Eq.~(\ref{eq:pantheon_distance}) while holding fixed the $z_{\rm HD}$ calibrated magnitudes and covariance (Table~\ref{tab:frames} and Fig.~\ref{fig:app_frames}).

On All 1701 (Table~\ref{tab:subshell}), restoring $z_{\rm HD}\le0.01$ moves the global optimum away from the low $H_0$ branch across all three templates ($H_0$ from $73.35$ to $73.51\;\Hunit$, $p_{\rm scan}$ from $0.161$ to $0.718$). For the saturating ramp, the 2D $(H_0,\Omega_m)$ profile (Fig.~\ref{fig:app_frames}a) shows three disconnected $\Delta\chi^2\le1$ islands near $\Omega_m\simeq0.20$, $0.33$, and $0.49$, with the low $z_t$ branch demoted to a local minimum at $(H_0,\Omega_m)=(72.01,0.333)$, $z_t=0.0236$ ($\Delta\chi^2=0.60$, Fig.~\ref{fig:app_frames}b). Applying a Planck $\Omega_m=0.315\pm0.007$ prior removes the $\Omega_m\simeq0.20$ drift and settles at $H_0=73.17\;\Hunit$, $A=-0.023\;\mathrm{mag}$, $\Delta\chi^2_{67.4}=11.54$, $p_{\rm scan}=0.617\pm0.009$.

In the fixed covariance $z_{\rm CMB}$ substitution check (Table~\ref{tab:frames}, Fig.~\ref{fig:app_frames}c and~\ref{fig:app_frames}d), replacing $z_D=z_{\rm HD}$ with $z_{\rm CMB}$ under the $z_{\rm HD}$ calibrated covariance degrades baseline $\chi^2_{\rm null}$ by $+19.5$ ($0.0233\le z_{\rm HD}<0.8$), $+29.2$ ($0.01<z_{\rm HD}<0.8$), $+30.9$ (released), and $+58.2$ (All 1701). The larger relative $\Delta\chi^2$ values under $z_D=z_{\rm CMB}$ (up to $7.71$, $p_{\rm scan}=0.064$) therefore occur on much worse absolute fits ($\chi^2_{\rm ev}=1445.74$ vs.\ $1419.76$ on 1627 light curves) as the low $z_t$ template partially absorbs misspecified peculiar velocity residuals.

\begin{table*}[t]
\centering
\caption{Top: Complete subshell attribution of $0.01<z_{\rm HD}<0.0233$ under the saturating template ($z_0=0$, free $\Omega_m$). Bottom: Secondary All 1701 boundary check (restoring the 44 noncalibrator records at $z_{\rm HD}\le0.01$) across all three templates and external $\Omega_m$ priors. For the Planck and broad Gaussian prior rows, $\chi^2_{\rm null}$ and $\chi^2_{\rm ev}$ denote total $\chi^2$ including the external $\Omega_m$ prior penalty.}
\label{tab:subshell}
\footnotesize
\setlength{\tabcolsep}{3.0pt}
\resizebox{\linewidth}{!}{%
\begin{tabular}{llccccrrrr}
\toprule
Sample ($N_{\rm lc}$ / $N_{\rm CID}$) & Model / $\Omega_m$ & $H_0^0$ & $H_0^{\rm ev}$ & $A\;(\mathrm{mag})$ $[A]_{\Delta\chi^2\le1}$ & $z_t$ & $\Omega_m$ & $\chi^2_{\rm null}$ & $\chi^2_{\rm ev}$ & $\Delta\chi^2$ ($p_{\rm scan}$)\\
\midrule
$0.0233\le z<0.8$ (1412 / 1316) & Saturating, free $\Omega_m$ & 73.69 & 78.33 & $+0.175$ $[+0.077,+0.281]$ & 0.0316 & 0.350 & 1248.74 & 1244.61 & 4.12 (0.341)\\
$+\;(0.010<z<0.015)$ (1474 / 1360) & Saturating, free $\Omega_m$ & 73.53 & 70.24 & $-0.143$ $[-0.249,-0.072]$ & 0.0223 & 0.340 & 1286.62 & 1282.23 & 4.39 (0.323)\\
$+\;(0.015\le z<0.020)$ (1494 / 1380) & Saturating, free $\Omega_m$ & 73.55 & 73.68 & $+0.051$ $[+0.015,+0.217]$ & 0.3460 & 0.418 & 1326.88 & 1324.75 & 2.13 (---)\\
$+\;(0.020\le z<0.0233)$ (1483 / 1371) & Saturating, free $\Omega_m$ & 73.70 & 73.86 & $+0.046$ $[+0.015,+0.213]$ & 0.3167 & 0.405 & 1309.36 & 1307.15 & 2.21 (---)\\
$0.01<z<0.8$ (1627 / 1479) & Saturating, free $\Omega_m$ & 73.49 & 70.51 & $-0.133$ $[-0.200,-0.067]$ & 0.0214 & 0.345 & 1424.21 & 1419.76 & 4.45 (0.298)\\
$0.015\le z<0.8$ (1565 / 1435) & Saturating, free $\Omega_m$ & 73.60 & 73.71 & $+0.050$ $[+0.014,+0.243]$ & 0.3460 & 0.418 & 1387.18 & 1385.09 & 2.09 (0.786)\\
\midrule
All 1701 (1701 / 1543) & Saturating, free $\Omega_m$ & 73.43 & 73.48 & $-0.166$ $[-0.267,+0.309]$ & 0.7368 & 0.198 & 1522.43 & 1519.88 & 2.54 (0.718)\\
All 1701 (1701 / 1543) & Step, free $\Omega_m$ & 73.43 & 73.35 & $+0.167$ $[+0.113,+0.219]$ & 0.9742 & 0.358 & 1522.43 & 1512.80 & 9.63 (0.161)\\
All 1701 (1701 / 1543) & Delayed, free $\Omega_m$ & 73.43 & 73.51 & $-0.164$ $[-0.264,+0.304]$ & 0.7368 & 0.198 & 1522.43 & 1519.88 & 2.55 (0.675)\\
All 1701 (1701 / 1543) & Saturating, Planck $\Omega_m$ & 73.55 & 73.17 & $-0.023$ $[-0.100,-0.009]$ & 0.1567 & 0.315 & 1523.38 & 1520.95 & 2.43 (0.617)\\
All 1701 (1701 / 1543) & Saturating, broad $\Omega_m$ & 73.51 & 73.17 & $-0.023$ $[-0.107,+0.169]$ & 0.1567 & 0.315 & 1523.07 & 1520.95 & 2.12 (0.687)\\
All 1701 (1701 / 1543) & Saturating, $\Omega_m=0.30$ & 73.68 & 73.15 & $-0.031$ $[-0.061,-0.017]$ & 0.1586 & 0.300 & 1526.09 & 1521.35 & 4.74 (0.230)\\
\bottomrule
\end{tabular}}
\end{table*}

\begin{table*}[t]
\centering
\caption{Secondary fixed covariance redshift substitution diagnostic at fixed sample membership (saturating template, free $\Omega_m$). Absolute $\chi^2_{\rm null}$ and $\chi^2_{\rm ev}$ show that substituting $z_D=z_{\rm CMB}$ degrades fit quality under the $z_{\rm HD}$ calibrated covariance; $\Delta\mathrm{BIC}$ and $p_{\rm scan}$ compare evolving versus constant $M_B$ within each row only.}
\label{tab:frames}
\footnotesize
\setlength{\tabcolsep}{3.0pt}
\resizebox{\linewidth}{!}{%
\begin{tabular}{lccrrrrrrrrrr}
\toprule
Sample ($N_{\rm lc}$ / $N_{\rm CID}$) & $z_D$ & $z_M$ & $H_0^0$ & $H_0^{\rm ev}$ & $A\;(\mathrm{mag})$ & $z_t$ & $\chi^2_{\rm null}$ & $\chi^2_{\rm ev}$ & $\Delta\chi^2$ & $\Delta\chi^2_{67.4}$ & $\Delta\mathrm{BIC}$ & $p_{\rm scan}\pm\sigma_{\rm MC}$\\
\midrule
$0.0233\le z<0.8$ & HD & HD & 73.69 & 78.33 & $+0.175$ & 0.0316 & 1248.74 & 1244.61 & 4.12 & 5.54 & $+10.38$ & $0.341\pm0.009$\\
(1412 / 1316) & HD & CMB & 73.69 & 78.05 & $+0.165$ & 0.0319 & 1248.74 & 1244.55 & 4.19 & 5.29 & $+10.31$ & $0.325\pm0.009$\\
 & CMB & HD & 73.21 & 76.88 & $+0.139$ & 0.0315 & 1268.23 & 1265.67 & 2.56 & 3.72 & $+11.94$ & $0.647\pm0.009$\\
 & CMB & CMB & 73.21 & 75.96 & $+0.105$ & 0.0318 & 1268.23 & 1266.55 & 1.68 & 2.41 & $+12.83$ & $0.841\pm0.007$\\
\addlinespace[2pt]
$0.01<z<0.8$ & HD & HD & 73.49 & 70.51 & $-0.133$ & 0.0214 & 1424.21 & 1419.76 & 4.45 & 2.53 & $+10.34$ & $0.298\pm0.008$\\
(1627 / 1479) & HD & CMB & 73.49 & 70.66 & $-0.128$ & 0.0209 & 1424.21 & 1420.26 & 3.95 & 2.07 & $+10.83$ & $0.374\pm0.009$\\
 & CMB & HD & 73.05 & 69.58 & $-0.156$ & 0.0214 & 1453.45 & 1447.31 & 6.14 & 1.75 & $+8.65$ & $0.137\pm0.006$\\
 & CMB & CMB & 73.05 & 69.36 & $-0.166$ & 0.0218 & 1453.45 & 1445.74 & 7.71 & 1.14 & $+7.08$ & $0.064\pm0.004$\\
\addlinespace[2pt]
$z>0.01$ released & HD & HD & 73.53 & 70.58 & $-0.132$ & 0.0214 & 1452.02 & 1447.64 & 4.38 & 2.60 & $+10.45$ & $0.347\pm0.009$\\
(1657 / 1509) & HD & CMB & 73.53 & 70.72 & $-0.127$ & 0.0209 & 1452.02 & 1448.12 & 3.90 & 2.07 & $+10.93$ & $0.430\pm0.009$\\
 & CMB & HD & 73.10 & 69.66 & $-0.155$ & 0.0214 & 1482.95 & 1476.92 & 6.03 & 1.87 & $+8.79$ & $0.161\pm0.007$\\
 & CMB & CMB & 73.10 & 69.42 & $-0.166$ & 0.0218 & 1482.95 & 1475.32 & 7.64 & 1.25 & $+7.19$ & $0.078\pm0.005$\\
\addlinespace[2pt]
All 1701 & HD & HD & 73.43 & 73.48 & $-0.166$ & 0.7368 & 1522.43 & 1519.88 & 2.54 & 11.10 & $+12.34$ & $0.718\pm0.008$\\
(1701 / 1543) & HD & CMB & 73.43 & 73.48 & $-0.166$ & 0.7367 & 1522.43 & 1519.90 & 2.52 & 11.58 & $+12.35$ & $0.723\pm0.008$\\
 & CMB & HD & 72.88 & 71.91 & $-0.056$ & 0.0649 & 1580.63 & 1574.60 & 6.03 & 5.02 & $+8.84$ & $0.174\pm0.007$\\
 & CMB & CMB & 72.88 & 69.98 & $-0.135$ & 0.0218 & 1580.63 & 1572.98 & 7.66 & 3.39 & $+7.22$ & $0.075\pm0.005$\\
\bottomrule
\end{tabular}}
\end{table*}

\begin{thebibliography}{99}
\bibitem{Valentino} E.~Di Valentino, et al., Class. Quantum Grav. \textbf{38}, 153001 (2021)
\bibitem{huwang} J.~P.~Hu, F.~Y.~Wang, Universe \textbf{9}, 94 (2023)
\bibitem{hu2026} J.~P.~Hu, X.~D.~Jia, Z.~Y.~Zuo, T.~Z.~Yang, F.~Y.~Wang, Sci. China Phys. Mech. Astron. \textbf{56}, 240021 (2026)
\bibitem{riess} A.~G.~Riess et al., Astrophys. J. Lett. \textbf{934}, L7 (2022)
\bibitem{riess2016} A.~G.~Riess et al., Astrophys. J. \textbf{826}, 56 (2016)
\bibitem{riess2018} A.~G.~Riess et al., Astrophys. J. \textbf{861}, 126 (2018)
\bibitem{riess2019} A.~G.~Riess et al., Astrophys. J. \textbf{876}, 85 (2019)
\bibitem{planck} N.~Aghanim et al. (Planck Collaboration), Astron. Astrophys. \textbf{641}, A6 (2020)
\bibitem{poulin2019} V.~Poulin, T.~L.~Smith, T.~Karwal, M.~Kamionkowski, Phys. Rev. Lett. \textbf{122}, 221301 (2019)
\bibitem{kamionkowski2023} M.~Kamionkowski, A.~G.~Riess, Annu. Rev. Nucl. Part. Sci. \textbf{73}, 153 (2023)
\bibitem{bernal2016} J.~L.~Bernal, L.~Verde, A.~G.~Riess, J. Cosmol. Astropart. Phys. \textbf{10}, 019 (2016)
\bibitem{verde2019} L.~Verde, T.~Treu, A.~G.~Riess, Nat. Astron. \textbf{3}, 891 (2019)
\bibitem{knox2020} L.~Knox, M.~Millea, Phys. Rev. D \textbf{101}, 043533 (2020)
\bibitem{di2021} E.~Di Valentino et al., Class. Quantum Grav. \textbf{38}, 153001 (2021)
\bibitem{schoneberg2022} N.~Sch{\"o}neberg, G.~Franco Abell{\'a}n, A.~P{\'e}rez S{\'a}nchez, S.~J.~Witte, V.~Poulin, J.~Lesgourgues, Phys. Rep. \textbf{984}, 1 (2022)
\bibitem{shah2021} P.~Shah, P.~Lemos, O.~Lahav, Astron. Astrophys. Rev. \textbf{29}, 9 (2021)
\bibitem{abdalla2022} E.~Abdalla et al., J. High Energy Astrophys. \textbf{34}, 49 (2022)
\bibitem{camarenamarra2021} D.~Camarena, V.~Marra, Mon. Not. R. Astron. Soc. \textbf{504}, 5164 (2021). 
\bibitem{efstathiou2021} G.~Efstathiou, Mon. Not. R. Astron. Soc. \textbf{505}, 3866 (2021). 
\bibitem{camarenamarra2023} D.~Camarena, V.~Marra, in \emph{The Hubble Constant Tension} (Springer, Singapore, 2024), pp.~661--674
\bibitem{riess1998} A.~G.~Riess et al., Astron. J. \textbf{116}, 1009 (1998)
\bibitem{perlmutter1999} S.~Perlmutter et al., Astrophys. J. \textbf{517}, 565 (1999)
\bibitem{20251063H} J.~P.~Hu, X.~D.~Jia, D.~H.~Gao, J.~Z.~Gao, B.~Q.~Gao, F.~Y.~Wang, Mon. Not. R. Astron. Soc. \textbf{542}, 1063--1075 (2025). 
\bibitem{tripp1998} R.~Tripp, Astron. Astrophys. \textbf{331}, 815 (1998)
\bibitem{guy2007} J.~Guy et al., Astron. Astrophys. \textbf{466}, 11 (2007)
\bibitem{betoule2014} M.~Betoule et al., Astron. Astrophys. \textbf{568}, A22 (2014)
\bibitem{scolnic2018} D.~M.~Scolnic et al., Astrophys. J. \textbf{859}, 101 (2018)
\bibitem{scolnic} D.~Scolnic et al., Astrophys. J. \textbf{938}, 113 (2022)
\bibitem{brout} D.~Brout et al., Astrophys. J. \textbf{938}, 110 (2022)
\bibitem{202436H} J.~P.~Hu, X.~D.~Jia, J.~Hu, F.~Y.~Wang, Astrophys. J. Lett. \textbf{975}, L36 (2024). 
\bibitem{2024215H} J.~P.~Hu, J.~Hu, X.~D.~Jia, B.~Q.~Gao, F.~Y.~Wang, Astron. Astrophys. 
\textbf{689}, A215 (2024). 
\bibitem{reid2013} M.~J.~Reid et al., Astrophys. J. \textbf{767}, 154 (2013)
\bibitem{pesce2020} D.~W.~Pesce et al., Astrophys. J. Lett. \textbf{891}, L1 (2020)
\bibitem{pietrzynski2019} G.~Pietrzy{\'n}ski et al., Nature \textbf{567}, 200 (2019)
\bibitem{janglee2017} I.~S.~Jang, M.~G.~Lee, Astrophys. J. \textbf{835}, 28 (2017)
\bibitem{freedman2019} W.~L.~Freedman et al., Astrophys. J. \textbf{882}, 34 (2019)
\bibitem{freedman2021} W.~L.~Freedman, Astrophys. J. \textbf{919}, 16 (2021)
\bibitem{huang2020} C.~D.~Huang et al., Astrophys. J. \textbf{889}, 5 (2020)
\bibitem{riess2023} A.~G.~Riess, L.~Breuval, Proc. IAU \textbf{18}, 15 (2024). 
\bibitem{riess2024jwst} A.~G.~Riess et al., Astrophys. J. \textbf{977}, 120 (2024)
\bibitem{freedman2024} W.~L.~Freedman et al., Astrophys. J. \textbf{985}, 203 (2025)
\bibitem{kelly2010} P.~L.~Kelly, M.~Hicken, D.~L.~Burke, K.~S.~Mandel, R.~P.~Kirshner, Astrophys. J. \textbf{715}, 743 (2010)
\bibitem{rigault2013} M.~Rigault et al., Astron. Astrophys. \textbf{560}, A66 (2013)
\bibitem{rigault2018} M.~Rigault et al., Astron. Astrophys. \textbf{644}, A176 (2020)
\bibitem{kang2020} Y.~Kang, Y.-W.~Lee, Y.-L.~Kim, C.~Chung, C.~H.~Ree, Astrophys. J. \textbf{889}, 8 (2020). 
\bibitem{rose2020} B.~M.~Rose et al., Astrophys. J. Lett. \textbf{896}, L4 (2020). 
\bibitem{hu2017} J.~Hu, H.~Yu, F.~Y.~Wang, Astrophys. J. \textbf{836}, 107 (2017)
\bibitem{kessler2017} R.~Kessler, D.~Scolnic, Astrophys. J. \textbf{836}, 56 (2017)
\bibitem{brout2020} D.~Brout, D.~Scolnic, Astrophys. J. \textbf{909}, 26 (2021)
\bibitem{marra2013} V.~Marra, L.~Amendola, I.~Sawicki, W.~Valkenburg, Phys. Rev. Lett. \textbf{110}, 241305 (2013). 
\bibitem{wu2017} H.-Y.~Wu, D.~Huterer, Mon. Not. R. Astron. Soc. \textbf{471}, 4946 (2017). 
\bibitem{kenworthy2019} W.~D.~Kenworthy, D.~Scolnic, A.~Riess, Astrophys. J. \textbf{875}, 145 (2019). 
\bibitem{carr2022} A.~Carr et al., Publ. Astron. Soc. Aust. \textbf{39}, e046 (2022). 
\bibitem{peterson} E.~R.~Peterson et al., Astrophys. J. \textbf{938}, 112 (2022). 
\bibitem{des2024} T.~M.~C.~Abbott et al. (DES Collaboration), Astrophys. J. Lett. \textbf{973}, L14 (2024)
\bibitem{union3} D.~Rubin et al., Astrophys. J. \textbf{986}, 231 (2025)
\bibitem{desi2024} A.~G.~Adame et al. (DESI Collaboration), J. Cosmol. Astropart. Phys. \textbf{02}, 021 (2025)
\bibitem{calderon2024} R.~Calderon et al., J. Cosmol. Astropart. Phys. \textbf{10}, 048 (2024)
\bibitem{desdovekie2026} B.~Popovic et al., Mon. Not. R. Astron. Soc. \textbf{548}, stag632 (2026). 
\bibitem{wang2023epjc} D.~Wang, Eur. Phys. J. C \textbf{83}, 813 (2023)
\bibitem{2022576H} J.~P.~Hu, F.~Y.~Wang, Mon. Not. R. Astron. Soc. \textbf{517}, 576--581 (2022). 
\bibitem{dinda2023} B.~R.~Dinda, N.~Banerjee, Phys. Rev. D \textbf{107}, 063513 (2023)
\bibitem{hu2023prd} J.~Hu, J.~P.~Hu, Z.~Li, W.~Zhao, J.~Chen, Phys. Rev. D \textbf{108}, 083024 (2023)
\bibitem{hu2026aa_cddr} J.~Hu, Y.~Liu, J.~P.~Hu, Z.~Li, Astron. Astrophys. \textbf{712}, A17 (2026). 
\bibitem{marra2021} V.~Marra, L.~Perivolaropoulos, Phys. Rev. D \textbf{104}, L021303 (2021). 
\bibitem{perivolaropoulos2022} L.~Perivolaropoulos, F.~Skara, Universe \textbf{8}, 502 (2022). 
\bibitem{perivolaropoulos2023} L.~Perivolaropoulos, F.~Skara, Mon. Not. R. Astron. Soc. \textbf{520}, 5110 (2023). 
\bibitem{transition} Y.~Liu, H.~Yu, P.~Wu, Phys. Rev. D \textbf{110}, L021304 (2024). 
\bibitem{malekjani2023} M.~Malekjani, R.~Mc Conville, E.~{\'O} Colg{\'a}in, S.~Pourojaghi, M.~M.~Sheikh-Jabbari, Eur. Phys. J. C \textbf{84}, 317 (2024). 
\bibitem{mukherjee2024} P.~Mukherjee, K.~F.~Dialektopoulos, J.~Levi Said, J.~Mifsud, J. Cosmol. Astropart. Phys. \textbf{09}, 060 (2024)
\bibitem{release} PantheonPlusSH0ES DataRelease (commit \texttt{c447f0fe}), \url{https://github.com/PantheonPlusSH0ES/DataRelease}
\bibitem{aic} K.~P.~Burnham, D.~R.~Anderson, \emph{Model Selection and Multimodel Inference}, 2nd edn. (Springer, New York, 2002)
\bibitem{bic} R.~E.~Kass, A.~E.~Raftery, J. Am. Stat. Assoc. \textbf{90}, 773 (1995)
\bibitem{lewis2019} A.~Lewis, J. Cosmol. Astropart. Phys. \textbf{08}, 025 (2025)
\end{thebibliography}
\end{document}